\documentclass[letterpaper,journal]{IEEEtran}
\usepackage{amsmath,amssymb,amsfonts}
\usepackage{algorithm}
\usepackage{algorithmic}
\usepackage{array}
\usepackage[caption=false,font=normalsize,labelfont=sf,textfont=sf]{subfig}
\usepackage{textcomp}
\usepackage{url}
\usepackage{graphicx}
\usepackage{placeins}
\usepackage{bm}
\usepackage{cite}

\newcommand{\zsem}{\mathbf{z}_{\mathrm{sem}}}
\newcommand{\zsemp}{\mathbf{z}'_{\mathrm{sem}}}
\newcommand{\zD}{\mathbf{z}_{D}}

\newcommand{\zDp}{\mathbf{z}'_{D}}
\newcommand{\xsec}{\mathbf{x}_{\mathrm{secret}}}
\newcommand{\xste}{\mathbf{x}_{\mathrm{stego}}}
\newcommand{\xstep}{\mathbf{x}'_{\mathrm{stego}}}
\newcommand{\xsecp}{\mathbf{x}'_{\mathrm{secret}}}

\newcommand{\Hcorr}{\mathbf{H}}
\newcommand{\Hbob}{\mathbf{H}'}
\newcommand{\Heve}{\mathbf{H}_{\!E}}
\newcommand{\Scorr}{\mathbf{S}}
\newcommand{\Sbob}{\mathbf{S}'}
\newcommand{\Seve}{\mathbf{S}_{\!E}}
\newcommand{\E}{\mathbb{E}}
\newcommand{\R}{\mathbb{R}}

\newcommand{\sg}{\mathrm{sg}}

\newcommand{\Ginv}{\mathcal{G}^{-1}}
\newtheorem{theorem}{Theorem}

\begin{document}

\title{CSI-Keyed Coverless Semantic Steganography via Lightweight Latent Adaptation}

\author{Jaein Lee, Hyunho Cha, and Jungwoo Lee%
\thanks{This work is in part supported by the National Research Foundation of Korea (NRF, RS-2024-00451435(20\%), RS-2024-00413957(20\%)), Institute of Information \& communications Technology Planning \& Evaluation (IITP, RS-2025-02305453(15\%), RS-2025-02273157(15\%), RS-2025-25442149(15\%) RS-2021-II211343(15\%)) grant funded by the Ministry of Science and ICT (MSIT), Institute of New Media and Communications(INMAC), and the BK21 FOUR program of the Education, Artificial Intelligence Graduate School Program (Seoul National University), and Research Program for Future ICT Pioneers, Seoul National University in 2026. An earlier version of this paper will be presented in part at the IEEE Global Communications Conference (GLOBECOM), Macau, China, Dec. 2026 \cite{jaein_globecom2026}.}
\thanks{Jaein Lee, Hyunho Cha, and Jungwoo Lee are with the Department of Electrical and
Computer Engineering, Seoul National University, Seoul, South Korea
(e-mail: jilee@cml.snu.ac.kr; ovalvo@snu.ac.kr; junglee@snu.ac.kr).}}

\maketitle
% Override the title-page style selected by IEEEtran.
\thispagestyle{plain}

\begin{abstract}
The prevalence of AI agents motivates wireless semantic communication that conceals sensitive observations while preserving reliable recovery. We propose a coverless semantic steganography framework that exploits reciprocal channel state information as a locally derived key, binding diffusion-based generation and recovery to the legitimate wireless link without distributing a separate steganographic key. High-level semantic adaptation through a lightweight CSI feature extractor and conditional normalizing flow, with the pretrained diffusion backbone frozen, supports privacy-aware communication among AI agents. Three fine-tuning objectives address denoising compatibility and reconstruction under semantic-channel noise, distinguishability between legitimate and wrong-key conditioning latents through bounded triplet separation, and compact information packing within designated semantic latent neighborhoods through Gaussian anchoring and volume regularization. Experiments on FFHQ and CelebA-HQ over QuaDRiGa-generated channels shows that legitimate reconstruction outperforms the best-informed eavesdropper by $6.20$ and $5.77$\,dB. At $8$ and $11$\,dB SNR, legitimate identity-match rates exceed twice this eavesdropper's across both datasets. Under time-division duplexing estimate mismatch, reconstruction on CelebA-HQ  loses $0.40$\,dB PSNR at $10$\,dB data-channel SNR and a transmitter-CSI normalized mean-square error of $-10.46$\,dB, demonstrating robustness within the tested mismatch range.
\end{abstract}


% ========================================================
% Introduction: communication requirements -> learned semantics -> security
% -> cover-based semantic hiding -> coverless generation and shared information.
% ========================================================
\section{Introduction}

Conventional communication systems primarily seek to deliver information
reliably and efficiently, with performance commonly measured by throughput,
error probability, and latency. Emerging sixth-generation (6G) networks are
expected to support a broader range of services by integrating communication,
sensing, computation, and intelligence at the network edge~\cite{ref20}.
Agentic artificial intelligence (AI) offers a means to adapt
communication decisions to user intentions, task requirements, and changing
channel conditions~\cite{ref10}.
Related multimodal large language model
frameworks incorporate user intent, environmental context, and channel
conditions into semantic encoding and resource-adaptive
reconstruction~\cite{Zhang2025Multimodal}.
The prospective use of agentic AI in personal assistants,
collaborative robots, and distributed monitoring motivates communication
mechanisms that preserve the information needed for autonomous decisions while
protecting sensitive observations. These requirements make the usefulness and
confidentiality of delivered information increasingly important alongside
bit-level reliability, motivating task-oriented semantic
communication~\cite{Grassucci2024Generative}.

Deep semantic communication provides a practical approach to this objective by
learning representations that preserve information relevant to reconstruction
or a downstream task. Deep neural encoders and decoders can learn nonlinear
dependencies in high-dimensional data that are difficult to capture with
tractable, manually specified statistical models. Joint training further allows
these representations to account for channel distortion and the chosen task
objective~\cite{Tan2026DiT}.
For example, deep joint source--channel coding (JSCC) has demonstrated
improved image reconstruction over conventional separation-based baselines in
bandwidth-constrained and low-signal-to-noise-ratio regimes, together with
gradual quality degradation as channel conditions worsen~\cite{bourtsoulatze2019deepjscc}.
Generative models extend this approach by using learned data priors to support
reconstruction from compact representations~\cite{Grassucci2023Generative}.
In particular, diffusion
autoencoders (DiffAE) provide a semantic conditioning code and a complementary
stochastic representation for image generation~\cite{ref9}.
However, a
representation that preserves useful semantics may also expose sensitive
content to an unintended receiver, making confidentiality an essential design
consideration~\cite{ref5}.

Protecting such content requires distinguishing confidentiality from the
concealment of communication. Cryptographic encryption protects
message contents through key-based transformations, while physical-layer
security exploits properties of the wireless channel to limit information
leakage~\cite{ref18,Du2023RethinkingSecurity}.
Recent secure semantic communication designs combine
artificial noise with diffusion-based denoising to impair eavesdropping while
supporting legitimate reconstruction~\cite{Boxiang2025Towards}.
Covert communication targets a different objective,
concealing the presence of a transmission from a monitoring
adversary~\cite{ref16,Chen2023CovertSurvey}.
Earlier work shows that artificial
noise generated by friendly nodes can improve covert
throughput~\cite{Soltani2018CovertNoise}.
A study of quasi-static fading examines
how the warden's channel uncertainty affects detection performance while
assuming a shared secret transmission schedule and private
codebook~\cite{Shahzad2021CovertUncertainty}.
These results depend on the
assumed interference environment and the information available to the
warden~\cite{Jiang2024Physical}.
Steganography instead seeks to conceal a secret
payload within an apparently innocuous carrier, offering a
complementary form of concealment~\cite{ref8}.
Conventional image steganography modifies
pixels or transform coefficients, creating a trade-off among payload capacity,
visual distortion, and detectability~\cite{ref12,ref13}.
Its robustness to ordinary image
processing does not necessarily extend to semantic communication as semantic
encoding may discard the details carrying the hidden payload, even when the
reconstructed image retains its apparent meaning~\cite{ref4}.
This limitation
motivates integrating the hiding operation into the learned communication
representation itself.

Following this direction requires evaluating security in terms of the semantic information available to an adversary, beyond conventional bit-level metrics. Cover-based semantic steganography
addresses concealment within this representation by embedding private
information into cover semantics or channel-input signals. Image semantic
steganography considers message recovery and concealment at both
the semantic-feature and reconstructed-image levels~\cite{ref4}.
An
invertible neural network (INN) framework combines private and
host channel inputs, aiming to make an intelligent eavesdropper recover
host-related content~\cite{ref5}.
Controllable semantic steganography
further explores generated cover semantics and reversible semantic mappings
to improve efficiency and resistance to inference attacks~\cite{ref6}.
INNs are attractive
because their forward transformations have explicitly defined
inverses, providing a consistent rule for embedding and
recovery~\cite{dinh2016density,Chen2024CommIN}.
However, possessing corresponding inputs and conditions where channel distortion
or unavailable auxiliary variables can still cause reconstruction
errors and not guarantee perfect recovery~\cite{ref5,ref14}.
Although these approaches integrate concealment with semantic transmission,
their reliance on a host representation or reproducible cover semantics leaves
open how to generate an innocuous carrier and establish its recovery
conditions in a wireless deployment.

Diffusion-based coverless semantic steganography addresses the carrier
requirement by generating stego images directly from latent representations.
SemSteDiff combines semantic-key-conditioned diffusion with JSCC,
using a key agreement center to distribute the private and public semantic
keys needed by legitimate users~\cite{ref7}.
AgentSemSteCom introduces
agentic coordination and token-controlled generation, eliminating the need for
private semantic keys while retaining a key management center for digital
tokens and shared semantic features~\cite{ref8}.
These developments improve the flexibility
of stego-image generation, but also show that removing a pre-existing cover
image does not eliminate the need to establish consistent information at both
ends of the link. In a wireless deployment, the provisioning, synchronization,
and protection of this information are part of the communication protocol.
For autonomous devices operating over changing links, this motivates examining
whether locally measured channel information can supply the channel-dependent
component of the generative condition.

Channel state information (CSI) provides a candidate source of such shared
physical information. Under time-division duplexing (TDD) and the assumed
reciprocity model, legitimate terminals can obtain matching channel
observations, while an eavesdropper may observe
a different propagation channel~\cite{zhang2016key}.
The challenge is to map
these observations into conditions compatible with a pretrained generative
model while preserving legitimate recovery under transmission noise and
separating recovery under mismatched CSI. Addressing this challenge connects
the practical sharing requirements of coverless steganography to the
channel-aware operation envisioned for autonomous wireless systems.

\begin{figure*}[!t]
\centering
% trim order: left bottom right top; clip removes the image's white bottom margin.
\includegraphics[width=\textwidth,trim=0 22bp 0 0,clip]{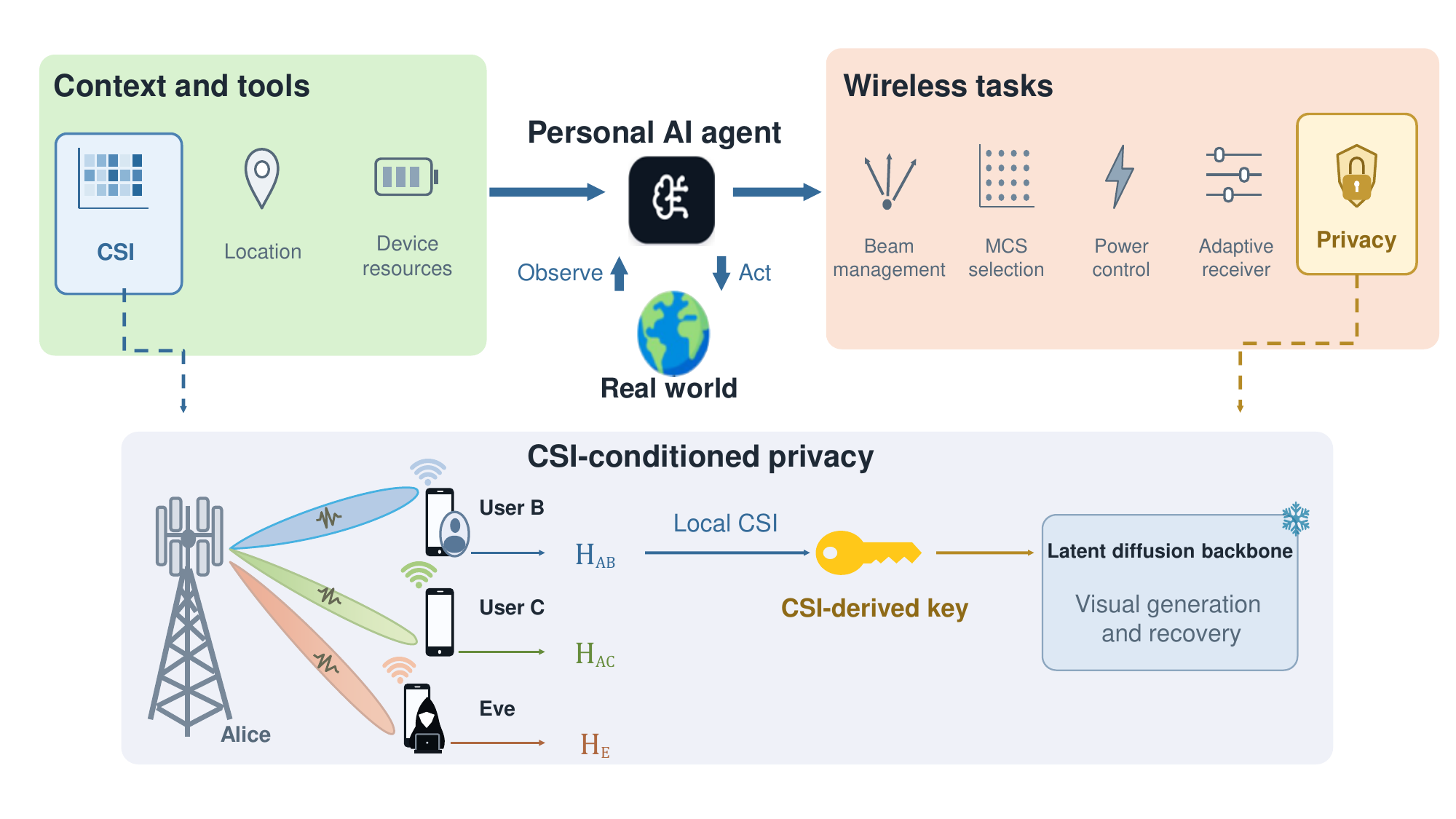}
\caption{CSI-enabled privacy for agentic wireless communication. A resource-constrained personal agent selects wireless tasks from its local context, and the CSI of each link ($\mathbf{H}_{AB}$, $\mathbf{H}_{AC}$, $\mathbf{H}_{E}$) serves as a link-specific privacy source. The CSI descriptor is derived locally at each legitimate terminal, avoiding explicit transmission of the CSI-derived conditioning key.}
\label{fig:overview}
\end{figure*}

To this end, we propose a CSI-conditioned coverless semantic steganography
framework built on a frozen DiffAE backbone. A trainable CSI feature extractor
and a conditional normalizing flow transform the secret image's semantic code
into a channel-dependent conditioning latent. With shared model parameters,
each legitimate terminal obtains the CSI descriptor locally and combines it
with the available semantic code. The protocol
retains semantic side information and model synchronization, while
using local CSI to supply the channel-dependent conditioning component. We
jointly train the added modules to balance generative fidelity, tolerance to
semantic-channel noise, and separation under mismatched CSI. This mechanism
could support confidential visual exchange in future systems operated by AI
agents, as illustrated in Fig.~\ref{fig:overview}.

The main contributions of this paper are summarized as follows.
\begin{itemize}
\item \textbf{CSI-conditioned coverless semantic steganography}

We integrate locally observed CSI into the generative conditioning latent through a conditional Real-NVP flow. The design ties the conditioning transformation to the legitimate wireless link and evaluates secret-image recovery when the receiver uses matched or mismatched CSI.

\item \textbf{Adaptation with a frozen generative backbone.}

We train the CSI feature extractor and conditional flow while keeping the
DiffAE semantic encoder and denoiser fixed. This confines adaptation to the
added conditioning modules and avoids retraining the generative backbone.

\item \textbf{Joint training for fidelity, robustness, and CSI sensitivity}

We combine a noise-aware diffusion objective, a bounded contrastive objective with a positive free zone, and per-dimension Gaussian-inspired anchoring. The flow's tractable log-Jacobian determinant supplies convenience in formulation of compact but diverse stego images generating latent space, complementing its penalty on deviation from the original semantic code.

\item \textbf{Evaluation with simulated wireless channels}

Using FFHQ images and QuaDRiGa-generated CSI, we evaluate secret-image reconstruction and identity recovery across SNRs and the specified eavesdropper models.
The evaluation characterizes the reconstruction gap between legitimate
receivers and receivers with mismatched CSI.
\end{itemize}

% Fig. 1 -- CSI-enabled privacy overview (source placed here so that the
% two-column float lands at the top of page 3)
% =====================================================================

% ========================================================
\section{Related Work}
% ========================================================

\subsection{Cover-Based Semantic Steganography and Invertible Mappings}

Cover-based semantic steganography incorporates the hiding mechanism into the
representations processed by the communication system. \cite{ref4} embed messages into cover-image semantic features and consider
concealment and extraction during transmission and after image reconstruction.
\cite{ref5} address intelligent eavesdroppers with
model-inversion capabilities under glass-box and closed-box access assumptions.
Their INN-based module combines a private image's channel input with that of a
non-sensitive host and trains the resulting signal to resemble the host input.
\cite{ref6} investigate controllable cover semantics and a
reversible mapping between secret and steganographic representations, with
attention to communication efficiency and inference attacks. These methods
motivate hiding at the semantic or signal level, while retaining a cover or
host representation as part of the construction.

The utility of an INN lies in the explicit inverse of its learned forward
mapping. Related
generative image-hiding work uses cascaded invertible networks and separate
recovery processing to improve resistance to JPEG compression~\cite{ref14},
illustrating that robustness requires additional design beyond invertibility
alone. Invertibility and
tractable Jacobian are architectural properties, whereas robustness and
sensitivity to incorrect CSI must be assessed through training and receiver
evaluation.

% =====================================================================
% Fig. 2 -- Overall framework (source placed here so that the
% two-column float lands at the top of page 4)
% =====================================================================
\begin{figure*}[!t]
\centering
\includegraphics[width=\textwidth]{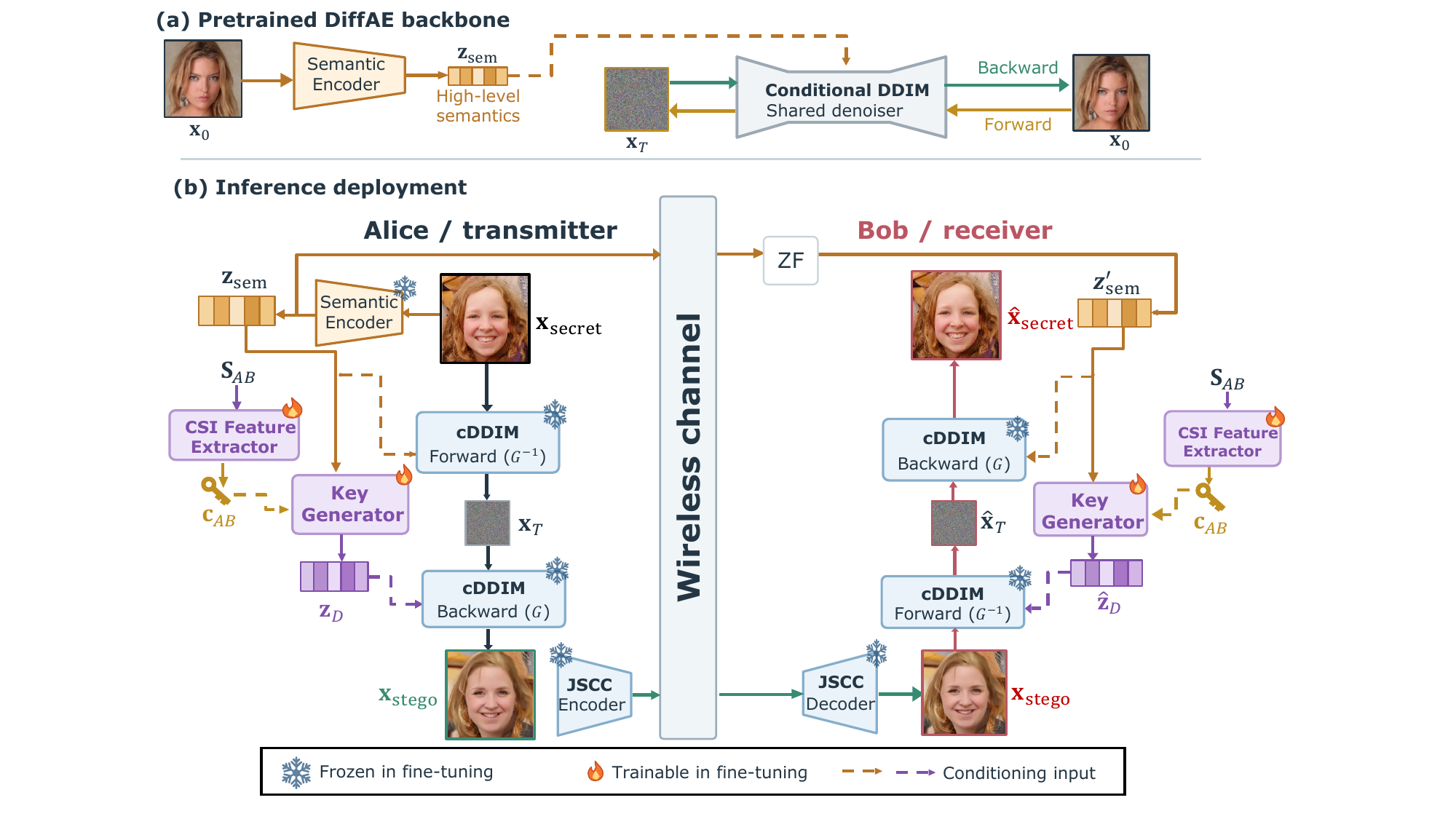}
\caption{Overall framework. (a) Pretrained DiffAE backbone: the semantic encoder $E_\phi$ and the conditional DDIM denoiser $\epsilon_\theta$ are trained jointly, and the high-level semantic code $\zsem$ conditions both DDIM directions. (b) Inference deployment: Alice maps $\zsem$ and the CSI descriptor $\bm{c}_{AB}$ to $\zD$ through the CSI feature extractor $g_\xi$ and the key generator $f_\psi$, renders $\xste=\mathcal{G}(\zD;\bm{x}_T)$, and transmits it with JSCC. Bob regenerates the same key from reciprocal CSI and inverts the chain to recover the private image. Only $g_\xi$ and $f_\psi$ are trained during fine-tuning.}
\label{fig:framework}
\end{figure*}

\subsection{Diffusion-Based Coverless Semantic Steganography}

Generative steganography constructs a carrier through synthesis, expanding the
design space beyond modification of an existing cover image. \cite{ref13} combine image compression, error correction, and a
representation-to-latent mapping with diffusion-based stego-image generation.
Hierarchical diffusion steganography combines diffusion and flow
models to allocate different levels of recovery robustness to hidden content~\cite{ref15}.
These image-hiding approaches highlight the importance of jointly designing
generation and recovery for the anticipated distortions. F-DDIM~\cite{ref12} provides a closely related architectural foundation by
using image-derived semantic guidance for facial-image steganography and
embedding a semantic sub-code to support recovery without a separate
secret-key exchange. Our work builds on
semantic-conditioned diffusion generation to study how wireless CSI can
control the latent transformation, with the semantic side link and channel
distortions specified explicitly in communication.

For wireless semantic communication, SemSteDiff~\cite{ref7} uses image-derived
private semantic descriptions and corresponding public prompts to guide
coverless generation, with JSCC supporting transmission over noisy channels.
Its system model includes a key agreement center that stores and distributes
the semantic key pair. AgentSemSteCom~\cite{ref8} replaces private semantic
keys with a user-defined digital token that controls reference-image generation
and latent perturbation. Its coupled invertible diffusion trajectories support
recovery, while its key management center distributes the token and manages
shared semantic features. Thus, both systems explicitly account for shared
recovery information, although the form and role of that information differ.
Their system models motivate our focus on the source of the channel-dependent
condition. We investigate CSI-conditioned latent mapping under stated
reciprocity and semantic-side-information assumptions. The resulting mechanism
provides a component for autonomous semantic communication whose practicality
can be evaluated together with channel estimation and model synchronization.

% ========================================================
\section{System Model and Preliminaries}
% ========================================================
Table~\ref{tab:notation} summarizes the principal mathematical notation
used in the system model, CSI-to-latent mapping, and training objectives.
Bold symbols denote vectors or matrices. A prime identifies a
receiver-side quantity, while the subscripts $AB$ and $E$ identify
the legitimate link and the eavesdropper, respectively.

\begin{table*}[!t]
\caption{Principal Mathematical Notation}
\label{tab:notation}
\centering
\footnotesize
\renewcommand{\arraystretch}{1.12}
\setlength{\tabcolsep}{5pt}
\begin{tabular}{@{}>{\raggedright\arraybackslash}p{0.27\textwidth}
                    >{\raggedright\arraybackslash}p{\dimexpr0.73\textwidth-10pt\relax}@{}}
\hline
\textbf{Notation} & \textbf{Definition} \\
\hline
\multicolumn{2}{@{}l}{\textit{Images, semantic codes, and diffusion backbone}} \\
$\xsec,\;\xsecp$ & Original private image and Bob's recovered private image. \\
$\xste,\;\xstep$ & Generated stego image and received stego image \\
$\zsem,\;\zsemp$ & Clean semantic code $E_\phi(\xsec)$ and its channel-corrupted estimate at Bob. \\
$\zD,\;\zDp$ & Diffusion conditioning codes computed by Alice and Bob from the CSI descriptor, respectively. \\
$E_\phi,\;\epsilon_\theta$ & DiffAE semantic encoder and conditional noise-prediction network which are both frozen during fine-tuning. \\
$\beta_t,\;\bar\alpha_t$ & Diffusion noise-schedule variance and cumulative signal coefficient $\bar\alpha_t=\prod_{s=1}^{t}(1-\beta_s)$. \\
\hline
\multicolumn{2}{@{}l}{\textit{Wireless channels and CSI descriptors}} \\
$\Hcorr,\;\Hbob,\;\Heve$ & CSI matrices observed by Alice, Bob, and Eve. Ideal TDD reciprocity gives $\Hbob=\Hcorr$. \\
$N_t,\;N_f$ & Numbers of transmit antennas and subcarriers.\\
$\Scorr,\;\Sbob,\;\Seve$ & Transformed CSI at Alice, Bob, and Eve.\\
$g_\xi$ & Trainable CSI feature extractor. \\
$\bm c$ & Generic descriptor, $\bm c_{AB}=g_\xi(\bm S_{AB})$ is the legitimate key and $\bm c_E=g_\xi(\bm S_E)$ is Eve's key. \\
$\bm n_J,\;\Sigma_J$ & Semantic-channel residual and its conditional covariance. \\
\hline
\multicolumn{2}{@{}l}{\textit{Training objectives and probability distributions}} \\
$\bm a_i,\;\bm p_i,\;\bm e_{ik}$ & Clean legitimate anchor, noisy-semantic legitimate positive, and clean-semantic Eve negative in $\mathcal L_2$. \\
$\kappa_\epsilon(d),\;\epsilon,\;m_+$ & Bounded logarithmic similarity, its positive numerical parameter, and the positive-pair distance tolerance. \\
$q_\sigma(\bm v\mid\bm\mu),\;\sigma,\;\bm\mu$ & Gaussian reference density, per-coordinate reference standard deviation, and reference center. \\
$\widetilde p_\psi(\bm u\mid\bm\mu,\bm c)$ & Normalized flow-input density when the Gaussian reference center $\bm\mu$ and descriptor $\bm c$ are fixed. \\
$f_\psi,\;f_\psi^{-1}$ & Trainable conditional Real-NVP mapping and its inverse for a fixed CSI descriptor. \\
$N_b,\;\bm u^{(k)}$ & Number of affine coupling blocks and latent after block $k$, with $\bm u^{(0)}=\zsem$ and $\bm u^{(N_b)}=\zD$. \\
$\bm m^{(k)},\;\bar{\bm m}^{(k)}$ & Binary coupling mask and its complement; mask subscripts select the corresponding coordinates. \\
$\bm s_\psi^{(k)},\;\bm t_\psi^{(k)}$ & Log-scale and shift outputs of coupling block $k$; $\odot$ denotes elementwise multiplication. \\
$J_{f_\psi},\;\beta(\bm z,\bm c)$ & Flow Jacobian with respect to the semantic input and its log absolute determinant $\log|\det J_{f_\psi}|$.\\
\hline
\end{tabular}
\end{table*}

\subsection{DiffAE-based Backbone Network}
\label{ssec:fddim}

The semantic encoder of DiffAE, $E_\phi$ is a CNN that maps an image to a non-spatial semantic vector and is trained 
jointly with the conditional U-Net $\epsilon_\theta$ under the
single denoising objective
\begin{equation}
\mathcal{L}_{\mathrm{simple}}
\;=\;
\sum_{t=1}^{T}\E_{x_0,\epsilon}\left[\bigl\|\bm{\epsilon}-\epsilon_\theta(\bm{x}_t,t,\zsem)\bigr\|_2^2 \,\right],
\label{eq:simple}
\end{equation}
where $\bm{x}_t=\sqrt{\bar\alpha_t}\,\mathbf{x}_0+\sqrt{1-\bar\alpha_t}\,\bm{\epsilon}$,
$\bm{\epsilon}\!\sim\!\mathcal{N}(0,I)$, $\bm \zsem=E_\phi(\xsec)$, and
$\bar\alpha_t\!=\!\prod_{s=1}^{t}(1-\beta_s)$ is the cumulative product
of the linear noise schedule $\beta_s$. Because the encoder receives gradients through the conditioning pathway, it learns features that help the denoiser predict the injected noise across timesteps. This objective encourages useful semantic conditioning but does not explicitly enforce a complete separation between high-level semantics and pixel-level detail. As shown in Fig.~\ref{fig:framework}(a), the DiffAE backbone pairs this encoder with a conditional denoising U-Net $\epsilon_\theta(\bm{x}_t,t,\bm{z})$ that takes a noisy image $\bm{x}_t$, a timestep $t\!\in\!\{1,\dots,T\}$, and a
conditioning vector $\bm{z}$, and predicts the noise component of
$\bm{x}_t$. The deterministic DDIM update from timestep $t$ to a target step $s$ is
\begin{align}
\bm{x}_s &= \sqrt{\bar\alpha_s}\,f_\theta(\bm{x}_t,t,\bm{z})
+\sqrt{1-\bar\alpha_s}\,\epsilon_\theta(\bm{x}_t,t,\bm{z}),
\label{eq:ddim-update}\\
f_\theta(\bm{x}_t,t,\bm{z}) &=
\frac{\bm{x}_t-\sqrt{1-\bar\alpha_t}\,\epsilon_\theta(\bm{x}_t,t,\bm{z})}{\sqrt{\bar\alpha_t}},
\nonumber
\end{align}
where $f_\theta$ is the predicted clean image \cite{ref9}. With $s=t-1$,
\eqref{eq:ddim-update} is the DDIM sampler, while $s=t+1$ leads to the DDIM
encoder used in \cite{ref9,ref12}. Both directions evaluate $\epsilon_\theta$
at $(\bm{x}_t,t)$, so the encoder reuses the current noise estimate in place
of the unavailable estimate at $(\bm{x}_{t+1},t+1)$. The two directions are
the forward and backward Euler discretizations of the same probability-flow
ODE and invert each other up to a discretization error that vanishes as the
number of steps grows.

Based on the conditional generation enabled architecture DiffAE, F-DDIM has proposed two-stage steganography framework by applying different condition to convert the private image to stego image under cover image existing assumption \cite{ref12}.

\noindent\textbf{Pass 1 Deterministic encoding $\mathcal{G}^{-1}$}
iterates \eqref{eq:ddim-update} forward ($s\!=\!t\!+\!1$) for
$t=0,1,\dots,T\!-1$ with initialization $\mathbf{x}_0\!=\!\xsec$ and
conditioning $\bm{z}\!=\!\zsem$ yields the stochastic sub-code $\bm{x}_T \;= \Ginv(\xsec;\zsem)$.

\smallskip
\noindent\textbf{Pass 2 Deterministic decoding $\mathcal{G}$}
iterates \eqref{eq:ddim-update} backward ($s\!=\!t\!-\!1$) for
$t=T,T\!-\!1,\dots,1$ with initialization $\mathbf{x}_T$ from
deterministic encoding and conditioning $\mathbf{z}\!=\!\zD$ yields the
stego image $\xste = \mathcal{G}(\zD;\bm{x}_T).$

The decoder $\mathcal{G}$ maps the stochastic sub-code to an image whose high-level appearance is influenced by the conditioning vector. Reusing $\mathbf{x}_T$ with a different condition $\zD\!\neq\!\zsem$ changes the generated image while retaining information carried by the stochastic sub-code. In our framework, the receiver combines the received semantic code with its CSI descriptor to compute the condition used for inversion and reconstruction. The stego image is synthesized under the CSI-dependent condition, rather than obtained by modifying the pixels of a pre-existing carrier. We design the mapping to support legitimate recovery while separating conditioning codes obtained with mismatched CSI.

\subsection{Channel Model and TDD Reciprocity}
\label{ssec:channel}

We consider a wideband MISO system with $N_t$ transmit antennas and
$N_f$ subcarriers. The complex CSI array is
$\Hcorr\in\mathbb{C}^{N_t\times N_f}$. We assume that the legitimate transmitter (Alice) and receiver (Bob) acquire the
same CSI realization within the channel coherence time, i.e.
$\Hbob=\Hcorr$. The eavesdropper (Eve) observes a statistically independent realization $\Heve$.
The semantic latent $\zsem\in\mathbb{R}^{d_z}$ is transmitted to Bob
over a side link modeled as an effective additive Gaussian channel:
\begin{equation}
\begin{aligned}
\zsemp &= \zsem+\bm n_C,\\
\bm n_C\mid\zsem,\rho
&\sim\mathcal{N}\!\left(0,
\frac{\|\zsem\|_2^2}{d_z}10^{-\rho/10}I_{d_z}\right),
\end{aligned}
\label{eq:jscc}
\end{equation}
where $d_z$ is the semantic-latent dimension and $\rho$ is the target
SNR in dB. The noise variance is scaled by the per-sample latent
power $\|\zsem\|_2^2/d_z$. Bob then uses the reciprocal CSI and received semantic estimate to
recover the secret image $\xsecp$ from the received stego image $\xstep$.

% ========================================================
\section{Proposed CSI-to-Latent Mapping}
% ========================================================
\label{sec:arch}

Fig.~\ref{fig:framework}(b) depicts the inference deployment of the proposed
framework. Alice combines the semantic code $\zsem$ with the locally measured
CSI to form the conditioning latent $\zD$, and Bob repeats the same mapping
with reciprocal CSI. The two trainable modules that realize this mapping are
described next.

\subsection{CSI Feature Extractor $g_\xi$}
\label{ssec:gxi}

The complex MISO channel $\Hcorr\in\mathbb{C}^{N_t\times N_f}$ is
first transformed to its beam--delay (angle--delay) representation
$\bm S_{AB}=\mathbf{F}_a^H\,\Hcorr\,\mathbf{F}_d$, where $\mathbf{F}_a,\mathbf{F}_d$ are DFT matrices in the antenna and frequency domains. We then stack the
real and imaginary parts of $\bm S_{AB}$ and feed them through a small CNN
$g_\xi:\R^{2\times N_t\times N_f}\!\to\!\R^{d_c}$ to obtain a
compact CSI descriptor. Resolving the channel along the angle and
delay axes concentrates its energy into a small subset of coefficients,
as quantified in Table~\ref{tab:csi-sparsity}. This structure allows
shared convolutional filters to extract local patterns around dominant
multipath components before pooling them into a conditioning vector.
The representation thus provides a physically motivated basis for
learning compact CSI features.
Under matched CSI, $\Scorr=\Sbob=\bm S_{AB}$, so Alice and Bob
generate the same legitimate key $\bm c_{AB}=g_\xi(\bm S_{AB})$.
Eve instead generates $\bm c_E=g_\xi(\bm S_E)$ from her own
transformed CSI $\bm S_E$.
\subsection{Conditional Real-NVP Key Generator $f_\psi$}
\label{ssec:fpsi}

The key generator must combine the semantic code and the CSI descriptor
without discarding the information needed for latent recovery. We therefore
choose a conditional Real-NVP~\cite{dinh2016density}. It defines a dimension-preserving bijection $f_\psi(\cdot,\bm c):\R^{d_z}\to\R^{d_z}$ for each fixed
$\bm c$. Its affine couplings provide
an explicit inverse and a tractable Jacobian determinant. This architecture provides an invertible semantic transformation for each fixed CSI descriptor and a tractable log-Jacobian determinant for regularization. Sensitivity to mismatched CSI is encouraged by training, while matching outputs at the legitimate terminals requires matching inputs and shared parameters.

We use $N_b$ stacked affine coupling blocks, with
alternating masks $\mathbf{m}^{(k)}\in\{0,1\}^{d_z}$. Let
$\bm{u}^{(0)}\!=\!\zsem\in\R^{d_z}$, and let the generic
descriptor $\bm c$ denote either $\bm c_{AB}$ or $\bm c_E$.
For each $k=1,\dots,N_b$,
\begin{equation}
\begin{aligned}
\bm{u}^{(k)}_{\bm{m}^{(k)}} &= \bm{u}^{(k-1)}_{\bm{m}^{(k)}}, \\
\bm{u}^{(k)}_{\bar{\bm{m}}^{(k)}} &=
\bm{u}^{(k-1)}_{\bar{\bm{m}}^{(k)}}\!\odot\!
\exp\!\big(\bm{s}^{(k)}_\psi(\bm{u}^{(k-1)}_{\bm{m}^{(k)}},\bm{c})\big)
\\
&\quad+\,\bm{t}^{(k)}_\psi(\bm{u}^{(k-1)}_{\bm{m}^{(k)}},\bm{c}),
\end{aligned}
\label{eq:coupling}
\end{equation}
For $\bm c=\bm c_{AB}$, $\zD=\bm{u}^{(N_b)}$. Each $(\bm{s}^{(k)}_\psi,\bm{t}^{(k)}_\psi)$
is a small MLP that ingests both the masked half of the input and the
CSI conditioning $\bm{c}$. The Jacobian determinant is
\begin{equation}
\Big|\det\!\frac{\partial f_\psi}{\partial \zsem}\Big|
\;=\;
\exp\!\Big(\sum_{k=1}^{N_b}\,\bm{1}^\top\bm{s}^{(k)}_\psi\!
\big(\bm{u}^{(k-1)}_{\bm{m}^{(k)}},\bm{c}\big)\Big),
\label{eq:jac}
\end{equation}
so the mapping is exactly invertible given $\bm{c}$ and the parametric
dependence on $\bm{c}$ enters through both $\bm{s}^{(k)}_\psi$ and
$\bm{t}^{(k)}_\psi$. We henceforth write $\beta(\zsem,\bm{c})$ for the
aggregate log-det
$\sum_k\bm{1}^\top\bm{s}^{(k)}_\psi(\cdot,\bm{c})$.

For a fixed CSI descriptor \(\mathbf c\), each coupling block admits an explicit inverse. The preserved output coordinates allow the finite scale and shift to be recomputed, after which the remaining input coordinates are recovered by subtracting the shift and dividing by the nonzero scale as follows
\begin{equation}
\begin{aligned}
\bm{u}^{(k-1)}_{\bm{m}^{(k)}} &= \bm{u}^{(k)}_{\bm{m}^{(k)}}, \\
\bm{u}^{(k-1)}_{\bar{\bm{m}}^{(k)}} &=
\bigl(\bm{u}^{(k)}_{\bar{\bm{m}}^{(k)}}
-\bm{t}^{(k)}_\psi(\bm{u}^{(k)}_{\bm{m}^{(k)}},\bm{c})\bigr)
\\
&\quad\odot\exp\!\bigl(-\bm{s}^{(k)}_\psi(\bm{u}^{(k)}_{\bm{m}^{(k)}},\bm{c})\bigr), \;\; k=N_b,\dots,1.
\end{aligned}
\label{eq:coupling-inverse}
\end{equation}

We share the trained
parameters $(\psi,\xi)$ between Alice and Bob. Under matched CSI,
their conditioning codes are $\zD=f_\psi(\zsem,\bm c_{AB})$ and
$\zDp=f_\psi(\zsemp,\bm c_{AB})$.

% ========================================================
\section{Training Objectives}
% ========================================================
\label{sec:loss}
\subsection{Overview}
We freeze the DiffAE semantic encoder $E_\phi$ and denoising network
$\epsilon_\theta$, and jointly optimize only the CSI extractor $g_\xi$
and conditional flow $f_\psi$. Three objectives balance compatibility
with the diffusion backbone, separation under different CSI descriptors,
and Gaussian-inspired anchoring around the original semantic code.
%The selected configuration
%uses noisy conditioning for $\mathcal L_1$, clean Eve semantics for
%$\mathcal L_2$, and clean Alice conditioning for $\mathcal L_3$.

\subsection{$\mathcal{L}_1$: Denoising Compatibility under Semantic-Channel Noise}
\label{ssec:L1}
 As Bob conditions $\mathcal{G}^{-1}$ on $\zDp$
computed from a channel-corrupted $\zsemp$, the objective encourages $f_\psi$ to tolerate this corruption while preserving compatibility with the
frozen denoiser. CSI reciprocity matches the conditioning descriptor, but
it does not remove semantic-channel noise. We inject a residual into
the semantic code during training and use

\begin{equation}
\mathcal{L}_1
\!=\!
\E_{\xsec,t,\bm{\epsilon},\bm{n}_J}
\!\Big[\big\|\bm{\epsilon}\!-\!\bm{\epsilon}_\theta\!\big(
\bm{x}_t,t,\,
\zDp)
\big)\big\|_2^{2}\Big],
\label{eq:L1}
\end{equation}

where $\zDp=f_\psi(\zsem+\bm n_J,\bm c_{AB})$ and
$\bm c_{AB}=g_\xi(\bm S_{AB})$.
The vector $\bm{x}_t$ is the standard
forward-diffused noisy image at
timestep $t\!\sim\!\mathcal{U}\{1,\dots,T\}$,
$\bm{\epsilon}\!\sim\!\mathcal{N}(0,I)$ is the diffusion noise, and
$\bm{n}_J\!\sim\!\mathcal{N}(0,\Sigma_J)$ models the semantic-channel
residual. In the Gaussian-noise implementation, an SNR $\rho$ in dB
sets $\Sigma_J=P_z10^{-\rho/10}I_{d_z}$, where
$P_z=\|\zsem\|_2^2/d_z$ is computed per sample, and operating SNR $\rho$ is drawn from $\mathcal{U}[\mathrm{SNR}_{\mathrm{lo}},\mathrm{SNR}_{\mathrm{hi}}]$. Diffusion noise, semantic-channel noise,
and the anchoring scale introduced below are distinct quantities.

\subsection{$\mathcal{L}_2$: Bounded Triplet Separation with a Positive Margin}
\label{ssec:L2}

%\subsubsection{Anchor, positive, and negative branches}
We denote $\zsem^{(i)}=E_\phi(\xsec^{(i)})$,
$\bm c_{AB}^{(i)}=g_\xi(\bm S_{AB}^{(i)})$, and $\bm c_E^{(i,k)}=g_\xi(\bm S_E^{(i,k)})$ for image sample $i$. $\mathcal{L}_2$ is a bounded similarity-based triplet objective whose minimization reduces similarity to the closest sampled mismatched-CSI negative and increases legitimate-pair similarity when the positive-pair distance exceeds the tolerance.
The three branches are
\begin{equation}
\begin{aligned}
\bm a_i &= f_\psi(\zsem^{(i)},\bm c_{AB}^{(i)}), \;\;
\bm p_i = f_\psi(\zsem^{(i)}+\bm n_{J,i},\bm c_{AB}^{(i)}),\\
\bm e_{ik} &= f_\psi(\zsem^{(i)},\bm c_E^{(i,k)}),\quad k=1,\ldots,K
\end{aligned}
\label{eq:triplet-branches}
\end{equation}
where $\bm a_i$ is Alice's clean $\zD$, $\bm p_i$ is Bob's noisy
conditioning code, and $\bm e_{ik}$ changes only the CSI descriptor. We sample $K$ Eve channels from each legitimate channel's pool of
$64$ highly correlated candidates, ranked by the absolute inner product of unit-norm vectorized CSI.
We define positive pair distance as $d_i^+=\|\bar{\bm a}_i-\bm p_i\|_2$, and negative pair distance as
$d_{ik}^-=\|\bar{\bm a}_i-\bm e_{ik}\|_2.$ We use the detached anchor $\bar{\bm a}_i=\sg(\bm a_i)$ where $\sg$ preserves the forward value and stops its gradient. The same clean anchor provides a fixed reference for positive attraction
and negative repulsion during each gradient computation. Gradients from $\mathcal L_2$ update $\bm p_i$ and the selected $\bm e_{ik}$ through
both $f_\psi$ and $g_\xi$, while the direct gradient through
$\bar{\bm a}_i$ is zero. This asymmetric update is intended to stabilize
training by preventing the two contrastive terms from directly moving
their common reference, considering that all branches share trainable parameters.

We adopt decreasing logarithmic similarity measure for composite function with distance as
\begin{equation}
\kappa_{\epsilon}(d)=\log\frac{d^2+1}{d^2+\epsilon},
\qquad 0<\epsilon<1,
\label{eq:log-similarity}
\end{equation}
whose range is $(0,\log(1/\epsilon)]$ for finite $d\geq0$ \cite{joo2025constructing}.
For a positive-pair distance tolerance $m_+\geq0$, the implemented loss is
\begin{equation}
\mathcal L_2=\frac{1}{B}\sum_{i=1}^{B}
\left[
\max_{1\leq k\leq K}\kappa_{\epsilon}(d_{ik}^-)
-\kappa_{\epsilon}\bigl(\max\{d_i^+,m_+\}\bigr)
\right].
\label{eq:L2}
\end{equation}

%This is abounded, similarity-based triplet objective. 
In particular, $m_+$ specifies an absolute tolerance on the
positive distance: positive attraction stops once $d_i^+\leq m_+$,
and we refer to this region as the positive free zone. Conventional
triplet hinge losses instead use a relative separation margin between
positive and negative pairs~\cite{schroff2015facenet}.
The bounded negative term approaches zero as Eve distance increases, and reduces the incentive for unbounded repulsion but imposes no finite
upper bound on that distance.
Outside the positive free zone, the positive branch
learns tolerance to semantic-channel noise under the legitimate CSI. The design aims to keep legitimate clean and noisy codes sufficiently
close for reconstruction without rewarding their coincidence.
The negative branch retains exactly the same clean semantic code as
the anchor and changes only the CSI descriptor. Its separation objective
therefore encourages $g_\xi$ to extract channel-discriminative features
and $f_\psi$ to express those features in the final conditioning latent
$\zD$, rather than relying on differences in source-image semantics.

For small
$\epsilon$, the logarithmic similarity increases rapidly as the distance
decreases in the sub-unit regime. For $\sqrt{\epsilon}\ll d\ll1$, the similarity satisfies $\kappa_\epsilon(d)\approx-2\log d$.
With a zero positive-pair tolerance, reducing an already small positive distance can therefore substantially decrease the loss, even when the noisy conditioning code is adequate for reconstruction.
This incentive is especially pronounced when negative
pairs lie at larger distances, where the similarity varies more slowly.
The flow can respond by strongly contracting semantic perturbations.
Excessive local compression can make
meaningful feature differences numerically small and hinder an
expressive, well-separated latent representation.

%Besides preventing a singular logarithm, $\epsilon$ controls the maximum similarity and its distance-dependent slope:
%\begin{equation}
%\frac{d\kappa_{\epsilon}(d)}{dd}
%=-\frac{2d(1-\epsilon)}{(d^2+1)(d^2+\epsilon)}.
%\label{eq:log-similarity-slope}
%\end{equation}
%Decreasing $\epsilon$ raises the similarity ceiling and strengthens
%near-zero sensitivity, especially around distances of order
%$\sqrt{\epsilon}$. It is not a uniform loss multiplier or a separation
%threshold. The positive margin removes this near-zero attraction
%inside its free zone. 

\subsection{$\mathcal{L}_3$: Per-Dimension Gaussian Anchoring}
\label{subsec:L3}

The frozen DiffAE denoiser was trained with semantic codes from
$E_\phi$. Let $p_\phi$ denote the distribution of
$\bm Z=E_\phi(\bm X)$ induced by source images
$\bm X\sim p_{\mathrm{data}}$. Since the encoder is frozen,
$p_\phi$ is independent of the trainable parameters $\psi$ and $\xi$.
Large changes to these codes can degrade rendered images,
whereas unrestricted contraction can make the flow poorly conditioned.
We balance a penalty on displacement from the clean semantic code
with a term that discourages volume collapse. The Gaussian reference is
\begin{equation}
\begin{aligned}
q_\sigma(\bm v\mid\zsem^{(i)})
&=\frac{\exp\!\left(-\|\bm v-\zsem^{(i)}\|_2^2/(2\sigma^2)\right)}
{(2\pi\sigma^2)^{d_z/2}}.
\end{aligned}
\label{eq:gaussian-reference}
\end{equation}
Here $\sigma>0$ is the reference standard deviation per coordinate,
and the Gaussian reference has covariance $\sigma^2 I_{d_z}$.

Let $\bm C_\xi=g_\xi(\bm S_{AB})$ denote the random CSI descriptor,
and $\bm c$ denote one realization. For any reference center
$\bm\mu$ and descriptor realization $\bm c$, change of variables
through the bijective flow defines the conditional input density
\begin{equation}
\widetilde p_\psi(\bm u\mid\bm\mu,\bm c)
=q_\sigma(f_\psi(\bm u,\bm c)\mid\bm\mu)
\,\big|\det J_{f_\psi}(\bm u,\bm c)\big|.
\label{eq:fixed-gaussian-density}
\end{equation}
This density is normalized over $\bm u$ for every realized
$(\bm\mu,\bm c)$, with
$J_{f_\psi}(\bm u,\bm c)=\partial_{\bm u}f_\psi(\bm u,\bm c)$.
%Conditioning specifies the descriptor value for each evaluation;
Descriptors remain random across samples and $g_\xi$ remains trainable.
Its negative log-likelihood is
\begin{equation}
-\log\widetilde p_\psi
=\frac{\|f_\psi(\bm u,\bm c)-\bm\mu\|_2^2}{2\sigma^2}
-\beta(\bm u,\bm c)+C_\sigma,
\label{eq:gaussian-nll-motivation}
\end{equation}
where $\beta=\log|\det J_{f_\psi}|$ and
$C_\sigma=(d_z/2)\log(2\pi\sigma^2)$. This explains the positive
quadratic term and the negative log-determinant term. For a
prescribed reference center, averaging over independently sampled
semantic codes and CSI gives
\begin{equation}
\begin{aligned}
\mathcal J_{\mathrm{NLL}}(\psi,\xi;\bm\mu)
&=\E_{\bm Z,\bm S_{AB}}\!\left[
-\log\widetilde p_\psi(\bm Z\mid\bm\mu,\bm C_\xi)\right].
\end{aligned}
\label{eq:expected-gaussian-nll}
\end{equation}
%Here $\bm Z\sim p_\phi$ and $\bm S_{AB}\sim p_{\mathrm{CSI}}$.
This is a CSI-averaged conditional cross-entropy. Gradients
propagate through $\bm C_\xi$ in both the transformed code and
the log-determinant to optimize $\psi$ and $\xi$.
%Appendix~\ref{sec:entropy-regularization}
Theorem~\ref{thm:conditional-gaussian-maxent} 
inspires the isotropic reference by maximizing conditional entropy
under a displacement budget around each clean code, motivated by
the desired variation across random CSI keys. It then derives
the normalized input density in~\eqref{eq:fixed-gaussian-density}.

For the implemented objective, we evaluate the same NLL expression
using each sample's clean semantic code as its reference, omit
$C_\sigma$, and normalize by the latent dimension. The population
regularizer and its minibatch estimator are
%\begin{equation}
%\begin{aligned}
%\mathcal L_3
%&=\frac{1}{d_z}\E_{\substack{\bm Z\sim p_\phi\\
%\bm S_{AB}\sim p_{\mathrm{CSI}}}}
%\!\left[
%\frac{\|f_\psi(\bm Z,\bm c_{AB})-\sg(\bm Z)\|_2^2}{2\sigma^2}
%\right.\\[-1pt]
%&\hspace{5.2em}\left.-\beta(\bm Z,\bm c_{AB})\right].
%\end{aligned}
%\label{eq:L3}
%\end{equation}

%\begin{equation}
%\widehat{\mathcal L}_3=\frac{1}{B d_z}\sum_{i=1}^{B}
%\left[
%\frac{\|\bm a_i-\sg(\zsem^{(i)})\|_2^2}{2\sigma^2}
%-\beta(\zsem^{(i)},\bm c_{AB}^{(i)})
%\right].
%\label{eq:L3-minibatch}
%\end{equation}

\begin{equation}
\begin{aligned}[t]
\mathcal L_3
&=\frac{1}{d_z}\E
\!\left[
\frac{\|f_\psi(\bm Z,\bm C_\xi)-\sg(\bm Z)\|_2^2}{2\sigma^2}
-\beta(\bm Z,\bm C_\xi)\right]\\[2pt]
\widehat{\mathcal L}_3
&=\frac{1}{B d_z}\sum_{i=1}^{B}
\left[
\frac{\|\bm a_i-\sg(\zsem^{(i)})\|_2^2}{2\sigma^2}
-\beta(\zsem^{(i)},\bm c_{AB}^{(i)})
\right],
\end{aligned}
\label{eq:L3}
\end{equation}
where $\bm a_i=f_\psi(\zsem^{(i)},\bm c_{AB}^{(i)}).$ 
%and the expectation is over $\bm Z\sim p_\phi$ and $\bm S_{AB}\sim p_{\mathrm{CSI}}$.

\begin{theorem}[Conditional Gaussian maximum entropy]
\label{thm:conditional-gaussian-maxent}
Let $\bm V\in\R^{d_z}$ have conditional densities given $\bm U$
with positive definite covariances $\Sigma_{\bm u_0}$ and finite
conditional differential entropy, and assume
$\E|\log\det\Sigma_{\bm U}|<\infty$.
For a prescribed $\sigma>0$, if
\begin{equation}
\E\|\bm V-\bm U\|_2^2\leq d_z\sigma^2,
\label{eq:gaussian-reference-moment-budget}
\end{equation}
then
\begin{equation}
h(\bm V\mid\bm U)\leq\frac{d_z}{2}\log(2\pi e\sigma^2).
\label{eq:conditional-gaussian-maxent}
\end{equation}
Equality holds if and only if, for almost every $\bm u_0$,
$\bm V\mid\bm U=\bm u_0\sim
\mathcal N(\bm u_0,\sigma^2 I_{d_z})$.
\end{theorem}
\textit{The proof is provided in Appendix~\ref{sec:entropy-regularization}.}
\par\smallskip

Appendix~\ref{ssec:linearized-noisy-packing} presents a
constrained entropy-packing interpretation of $\mathcal L_3$
for a linearized semantic-channel model with a prescribed
error-energy tolerance, together with its assumptions and
supporting derivations.

%Each clean semantic code therefore defines its own Gaussian anchor.
%Theorem~\ref{thm:conditional-gaussian-maxent} establishes the exact
%conditional-likelihood interpretation of this sample-dependent
%construction and its entropy--displacement decomposition. The
%quadratic term limits departure from the original code, while the
%log-determinant term discourages volume collapse. The appendix
%distinguishes the desired variation across CSI keys from the
%conditional entropy across semantic inputs, averaged over the
%random descriptor, that is described by the flow Jacobian.

%However, replacing the fixed center
%$\bm\mu$ by the input $\zsem^{(i)}$ makes~\eqref{eq:L3} a
%Gaussian-inspired anchoring regularizer, not an exact normalized
%flow likelihood; it does not guarantee Gaussian residuals or
%covariance $\sigma^2 I_{d_z}$. Appendix~\ref{sec:gaussian-derivation}
%states the fixed-center distribution-matching argument and its limit.
%Even for truly Gaussian residuals, $\sigma$ is not a Euclidean radius:
%the root-mean-square radius would be $\sqrt{d_z}\sigma$. In the
%trained model, displacement and image naturalness must instead be
%measured. The log-determinant term regulates local volume, not
%individual singular values, so it alone does not guarantee a stable
%inverse under channel noise.

Within this tolerance, the noise-aware $\mathcal L_1$ continues to
train denoiser compatibility, and the negative term of $\mathcal L_2$
continues to separate Eve's conditioning codes. Together with the
anchoring and volume terms in $\mathcal L_3$, this allows compact
legitimate neighborhoods to coexist with informative latent variation
and CSI separation. The intended result is reliable reconstruction
over the anticipated distortion range while preserving a noise-tolerant,
expressive latent space.

Algorithm~\ref{alg:train} summarizes these branches. The joint objective contains the three terms
\begin{equation}
\mathcal{L}(\psi, \xi) \;=\; \mathcal{L}_1 + \lambda_2\, \mathcal{L}_2
+ \lambda_3\, \mathcal{L}_3.
\label{eq:total-objective}
\end{equation}

\begin{algorithm}[t]
\small
\caption{Joint Training with a Positive Free Zone and Gaussian Anchoring}
\label{alg:train}
\begin{algorithmic}[1]
\REQUIRE Frozen $E_\phi,\bm{\epsilon}_\theta$; trainable $\psi,\xi$;
batch size $B$; $K$ Eve candidates; $m_+,\epsilon,\sigma$;
loss weights $\lambda_2,\lambda_3$.
\FOR{step $s=1,\dots,T_{\max}$}
\STATE Sample minibatch $\{\xsec^{(i)}\}_{i=1}^B$.
\STATE Encode $\zsem^{(i)}=E_\phi(\xsec^{(i)})$ without gradients.
\STATE Sample semantic-channel residuals $\bm n_{J,i}$ at the
training SNR.
\STATE Sample legitimate CSI and $K$ Eve candidates per sample,
transform them into $\bm S_{AB}^{(i)},\bm S_E^{(i,k)}$.
\STATE Extract $\bm c_{AB}^{(i)}=g_\xi(\bm S_{AB}^{(i)})$ and
$\bm c_E^{(i,k)}=g_\xi(\bm S_E^{(i,k)})$.
\STATE Compute clean anchors $\bm a_i=f_\psi(\zsem^{(i)},\bm c_{AB}^{(i)})$
and their log-determinants $\beta_i=\beta(\zsem^{(i)},\bm c_{AB}^{(i)})$.
\STATE Set $\bar{\bm a}_i=\sg(\bm a_i)$ for $\mathcal L_2$ only.
\STATE Compute noisy positives
$\bm p_i=f_\psi(\zsem^{(i)}+\bm n_{J,i},\bm c_{AB}^{(i)})$.
\STATE Compute clean-semantic negatives
$\bm e_{ik}=f_\psi(\zsem^{(i)},\bm c_E^{(i,k)})$.
\STATE Sample $t_i\!\sim\!\mathcal{U}\{1,\dots,T\}$,
$\bm{\epsilon}^{(i)}\!\sim\!\mathcal{N}(0,I)$, and form
$\bm{x}_{t_i}^{(i)}$ by forward diffusion of $\xsec^{(i)}$.
\STATE Compute $\mathcal L_1$ with denoiser condition $\bm p_i$,
as in~\eqref{eq:L1}.
\STATE Compute distances and
$\mathcal L_2$ from~\eqref{eq:L2}, selecting the hardest sampled
negative and clamping the positive distance below by $m_+$.
\STATE Estimate $\mathcal L_3$ from clean $\bm a_i,\zsem^{(i)},\beta_i$
using~\eqref{eq:L3}, retaining gradients through $\bm a_i$.
\STATE Form the minibatch objective from~\eqref{eq:total-objective} and update
$(\psi,\xi)$ with AdamW.
\ENDFOR
\end{algorithmic}
\end{algorithm}

\section{Simulation Results and Analysis}
% Compact result floats; keep float-page gaps fixed instead of stretching them.
\setlength{\floatsep}{8pt plus 2pt minus 2pt}
\setlength{\textfloatsep}{10pt plus 2pt minus 2pt}
\setlength{\dblfloatsep}{8pt plus 2pt minus 2pt}
\setlength{\dbltextfloatsep}{10pt plus 2pt minus 2pt}
\setcounter{dbltopnumber}{3}
\renewcommand{\dbltopfraction}{0.9}
\makeatletter
\setlength{\@fptop}{0pt}
\setlength{\@fpsep}{10pt}
\setlength{\@fpbot}{0pt plus 1fil}
\setlength{\@dblfptop}{0pt}
\setlength{\@dblfpsep}{10pt}
\setlength{\@dblfpbot}{0pt plus 1fil}
\makeatother
\label{sec:experiments}

\subsection{Simulation Parameters}
\label{sec:simulation-parameters}

\subsubsection{Datasets}
We evaluate the proposed coverless CSI-keyed steganographic
communication system using a subset of Flickr-Faces-HQ
(FFHQ), resized to $256\!\times\!256$ pixels~\cite{karras2019ffhq}.
The training set consists of
$28{,}000$ images and a held-out evaluation subset of $1{,}000$
images. We additionally evaluate reconstruction and identity recovery
on held-out CelebA-HQ images at the same resolution~\cite{karras2018celebahq}. The wireless channel realizations are produced offline by the
QuaDRiGa channel simulator~\cite{jaeckel2014quadriga}.
We use the Berlin urban-macrocell LOS scenario at a carrier
frequency of $28$\,GHz, with $1{,}024$
randomly placed receivers within a $200$\,m radius around a single
base station. Each channel realization uses a 64-element uniform linear transmit array and a single omnidirectional receive antenna, with 128 orthogonal subcarriers spaced at 120 kHz.All reported evaluations use $50$ DDIM steps.
\subsubsection{Parameter Settings}
\begin{itemize}
\item \textbf{The CSI Feature Extractor $g_{\xi}$:} A four-stage
  convolutional encoder with channel widths
  $\{32,64,128,256\}$ produces a
  $512$-dimensional CSI descriptor. Eve channels are sampled uniformly from the $64$ most correlated
  other channels for each anchor, using the normalized complex
  correlation during training.

\item \textbf{The Conditional Real-NVP $f_{\psi}$:} The
  CSI-keyed steganographic key generator is implemented as a
  conditional Real-NVP composed of $N_b=8$ affine-coupling MLP blocks
  with a hidden width of $512$.

\item \textbf{The JSCC Image Channel:}
  The rendered stego image $\mathbf{x}_{\mathrm{stego}}$
  is transmitted through a frozen SwinJSCC or NTSCC backbone
  \cite{yang2025swinjscc, dai2022ntscc}. The JSCC is
  used solely for the SNR-sweep evaluation and is bypassed during
  training. The held-out
  evaluation sweeps the effective-channel SNR over $[5,20]$\,dB. The selected training configuration fixes the
  semantic-channel SNR at $7$\,dB. The SwinJSCC configuration uses
  $96$ output channels and a spatial downsampling factor of $16$.
  The NTSCC model was trained at $10$\,dB over an AWGN
  channel and is evaluated with rate-control parameter $\eta=0.2$,
  without transmitting its hyperprior side information. The channel
  bandwidth ratios (CBRs) including the contribution
  of $\zsem$, are derived as 0.064 for SwinJSCC and 0.037 for NTSCC.
  % CBR verified from SwinJSCC/net/network.py and the C96 encoder head;
  % NTSCC means and rate-index accounting: experiment_results/cbr_summary.csv
  % and experiment_results/cbr_provenance.json.

\item \textbf{Training Procedure:} We optimize the trainable parameters
  $\{\boldsymbol{\psi},\boldsymbol{\xi}\}$ using AdamW with zero weight decay and a constant learning rate of $1\!\times\!10^{-4}$.
  The selected configuration uses logarithmic triplets
  with $\lambda_2=0.5$, $m_+=1$, and $\epsilon=10^{-5}$.
  The per-dimension Gaussian anchoring regularizer uses
  $\lambda_3=0.05$ and $\sigma=0.07$.
  % Settings verified from the user-designated GPU 4 ckpt_040000.pt:
  % runs/lambda_l2_0.5/lambda_l3_0.05/hinge_margin_z3_12/lambda_l4_0.0/
  % flow_realnvp_blocks_8/train_snr_7.0dB/l2_detach_anchor/eve_clean/l3_clean/
  % l3_mode_gaussian_anchor_per_dim/l3_sigma_0.07/l4_terms_none/l2_eps_1e-05/
  % l2_pos_margin_1.0/scale_limit_none/realnvp_csi/ckpt_040000.pt
  % Figure inputs and hashes: experiment_results/manifest.json.
  % Rebuild PDFs with experiment_results/build_figures.py.

\item \textbf{The Threat-Model Evaluation:}  Evaluation benchmarks four recovery
  pipelines per SNR point using the same received stego image.
  Bob and Eve~3 observe independently noise-corrupted versions of the DiffAE semantic latent \(\mathbf{z}_{\mathrm{sem}}\), with Gaussian noise generated at the same target SNR.
  \begin{itemize}
    \item \textbf{Legitimate receiver (Bob):} Possesses both the
      LS-equalized semantic estimate $\mathbf{z}_{\mathrm{sem}}^{\prime}$
      and the correct CSI descriptor $\mathbf{c}_{AB}$.
    \item \textbf{Eavesdropper 1:} Eve 1 observes only the received stego image and uses it directly as the estimate of the secret image.
    \item \textbf{Eavesdropper 2:} Eve 2 has access to the shared models and its own CSI descriptor $\mathbf{c}_{E}$, but not to the transmitted semantic code. It estimates the stego conditioning code by re-encoding the received stego image, applies $f_{\psi}^{-1}$ with $\mathbf{c}_{E}$ to obtain a semantic estimate, and performs DDIM inversion and decoding using these estimates.
    \item \textbf{Eavesdropper 3:} Eve 3 has access to the shared models, the received stego image, and a separately corrupted semantic observation generated at the same SNR as Bob's. It follows Bob's recovery pipeline using its own CSI descriptor in place of the legitimate descriptor.
  \end{itemize}
\end{itemize}

\subsubsection{Evaluation Metrics}
Reconstruction quality is measured with peak signal-to-noise ratio (PSNR),
structural similarity (SSIM), and learned perceptual image patch
similarity (LPIPS)~\cite{zhang2018unreasonable}, each computed between the
recovered image and the secret image.
Since these metrics capture pixel- and perceptual-level fidelity but not
whether the secret identity itself is preserved, we additionally report an
identity-match rate as a detection metric.
Identity is represented by FaceNet embeddings extracted with an
Inception-ResNet-v1 model pretrained on
VGGFace2~\cite{schroff2015facenet,cao2018vggface2}.
%An MTCNN face box, enlarged by a total margin of $20$ pixels, is detected
%on the secret image and applied to both the secret image and the
%corresponding recovered image~\cite{zhang2016mtcnn}.
%If detection fails or the box is invalid, a central crop covering $80\%$
%of each image dimension is used instead. Every crop is resized to
%$160\!\times\!160$ pixels before embedding.
Let $\bm v_i^{\mathrm{ref}}$ and $\bm v_i^{(r)}$ denote the unit-normalized
embeddings of the $i$-th secret image and of the corresponding image
recovered by receiver $r$, respectively. A pair is counted as an identity
match when the cosine similarity between the two embeddings is at least
$0.7$. 
%The identity-match rate of receiver $r$ is then
%\begin{equation}
%R_{\mathrm{ID}}^{(r)}
%=\frac{100}{N_{\mathrm{eval}}}
%\sum_{i=1}^{N_{\mathrm{eval}}}
%\mathbf{1}\!\left\{
%(\bm v_i^{\mathrm{ref}})^\top\bm v_i^{(r)}\geq 0.7
%\right\}\ (\%),
%\label{eq:identity-match}
%\end{equation}
%where $N_{\mathrm{eval}}$ is the number of evaluated secret images and
%$\mathbf{1}\{\cdot\}$ is the indicator function.

\subsection{Main Results with SwinJSCC and NTSCC}
\label{ssec:main-swin}
\label{ssec:main-ntscc}
\begin{figure*}[!t]
\centering
\includegraphics[width=0.90\textwidth]{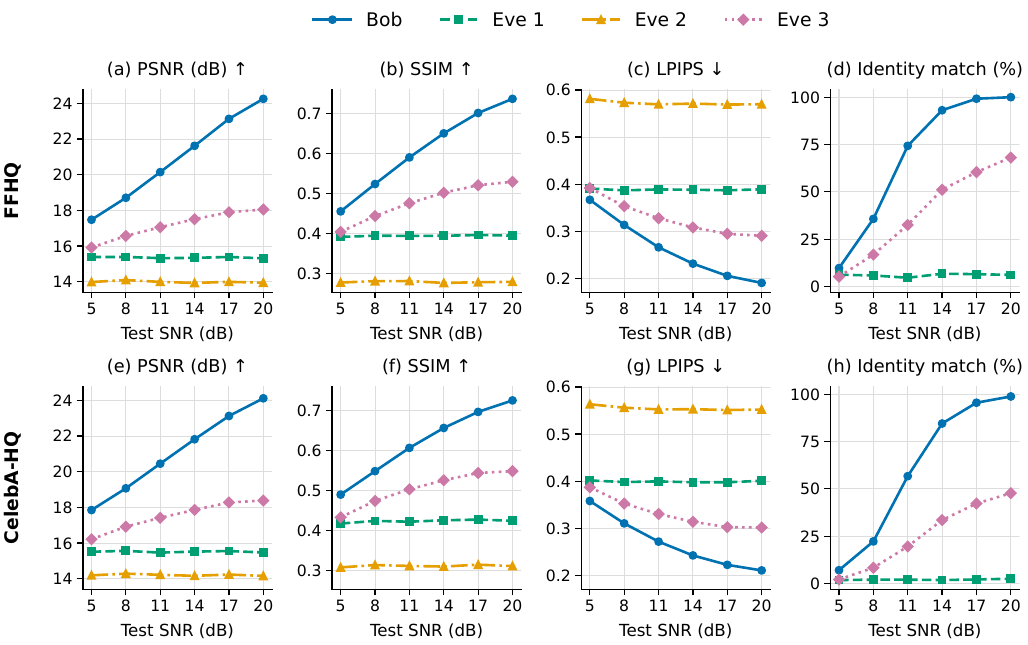}
\caption{Main results with SwinJSCC, $\sigma=0.07$, $m_+=1.0$, and
$T_{\mathrm{enc}}=T_{\mathrm{dec}}=50$. Each SNR point uses
1,000 images from FFHQ (top) or CelebA-HQ (bottom).
Columns show PSNR, SSIM, LPIPS, and the FaceNet identity-match
rate.}
\label{fig:main-swin}
\end{figure*}

\begin{figure*}[!t]
\centering
\includegraphics[width=0.90\textwidth]{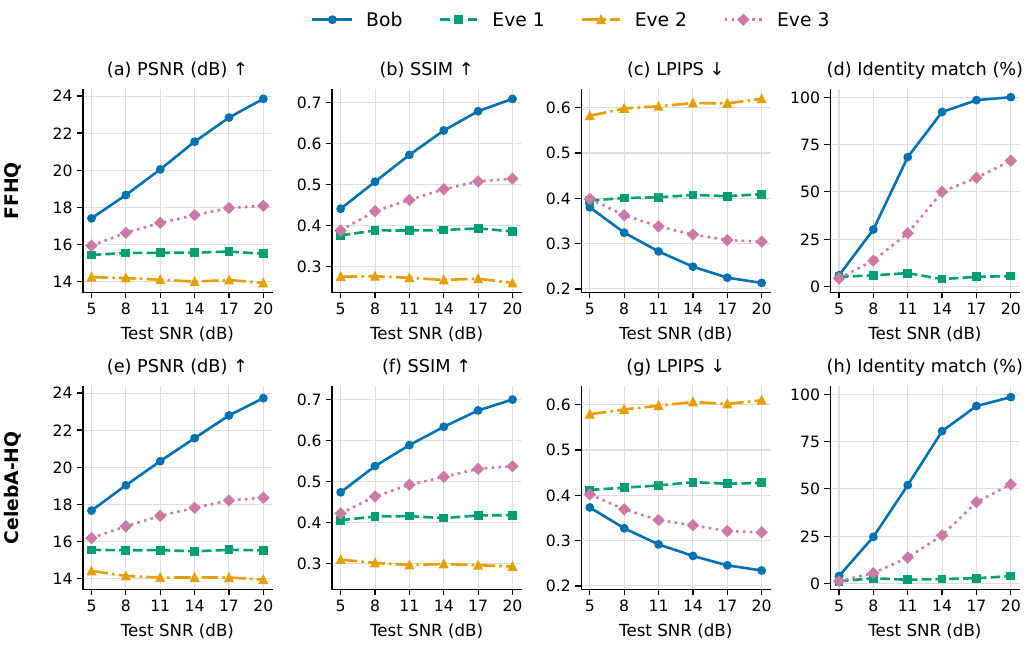}
\caption{Main results with NTSCC and the same CSI-to-latent model
as Fig.~\ref{fig:main-swin}. The NTSCC model uses
$\eta=0.2$. Columns show PSNR, SSIM, LPIPS, and the FaceNet
identity-match rate.}
\label{fig:main-ntscc}
\end{figure*}

Figures~\ref{fig:main-swin} and~\ref{fig:main-ntscc} evaluate the
proposed CSI-to-latent mapping with SwinJSCC and NTSCC,
respectively. Both backbones exhibit the same overall behavior.
Bob's reconstruction quality improves with test SNR, while the
eavesdroppers benefit less from the improved channel.
Bob's PSNR increases from $17.48$ to $24.25$\,dB with SwinJSCC
and from $17.40$ to $23.85$\,dB with NTSCC as the test SNR
increases from $5$ to $20$\,dB under evaluation with FFHQ. Eve~3 reaches
$18.05$ and $18.08$\,dB at $20$\,dB, respectively. CelebA-HQ shows a similar
separation. Bob and Eve~3 achieve $24.11$ versus $18.38$\,dB
with SwinJSCC, and $23.73$ versus $18.35$\,dB with NTSCC.
Together with the SSIM and LPIPS trends, these results support
the utility of matched CSI for legitimate recovery across both
image-channel backbones.

The identity-match results further distinguish Bob from Eve~3,
who has access to the semantic side link but lacks the legitimate
CSI. With SwinJSCC, at test SNRs of $8$ and $11$\,dB, Bob
achieves $35.7\%$ and $74.3\%$ on FFHQ, compared with Eve~3's
$16.8\%$ and $32.5\%$, where Bob's match rates are $2.13$ and $2.29$
times Eve~3's. The corresponding rates are
$22.2\%$ versus $8.3\%$ and $56.7\%$ versus $19.5\%$ on CelebA-HQ, giving
ratios of $2.67$ and $2.91$. At the same two SNRs, NTSCC yields
Bob-to-Eve~3 ratios of $2.20$ and $2.43$ on FFHQ, and $4.50$
and $3.80$ on CelebA-HQ. Thus, both backbones provide more than
twice Eve~3's identity-match rate on both datasets at these SNRs,
with a larger relative advantage on CelebA-HQ. Notably, with SwinJSCC, Bob maintains at least $2.07$ times
Eve~3's identity-match rate on CelebA-HQ at every tested SNR
from $5$ to $20$\,dB. Because the CSI-to-latent model is trained on FFHQ and evaluated
on CelebA-HQ without additional fine-tuning, this persistent
advantage provides evidence of cross-dataset generalization. 

%The legitimate-receiver advantage coexists with residual identity
%leakage to Eve~3. At $20$\,dB on FFHQ, Bob reaches a $100\%$
%identity-match rate with either backbone, while Eve~3 reaches
%$68.1\%$ with SwinJSCC and $66.4\%$ with NTSCC. Under SwinJSCC,
%Eve~1's rates are much lower, at $6.1\%$ on FFHQ and $2.5\%$
%on CelebA-HQ. These consistent trends demonstrate compatibility
%with both image codecs while showing that replacing the codec
%alone does not eliminate identity leakage through Eve~3's
%recovery pipeline.
% Ratios verified against saved threshold-0.7 measurements:
% experiment_results/identity_ratio_audit.json.

\subsection{Visual Results at 11 and 14 dB}
\begin{figure*}[!t]
\centering
\includegraphics[width=0.90\textwidth]{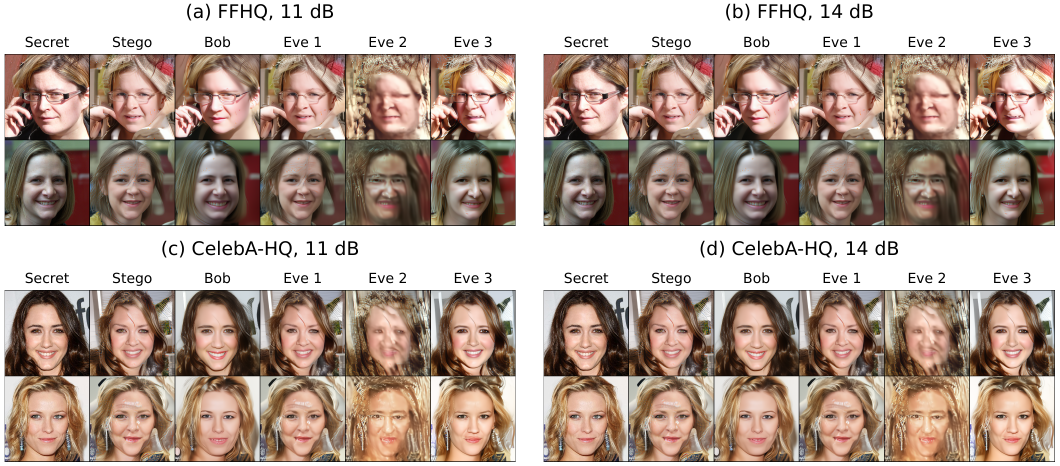}
\caption{Selected SwinJSCC reconstructions at test SNRs of 11 and
14 dB: (a)--(b) FFHQ and (c)--(d) CelebA-HQ, with two examples
per panel. Columns show the secret, generated stego before
transmission, Bob, Eve~1, Eve~2, and Eve~3. Eve~1 displays the
received stego.}
\label{fig:qualitative-comparison}
\end{figure*}

Figure~\ref{fig:qualitative-comparison} complements the aggregate
metrics with selected FFHQ and CelebA-HQ reconstructions at $11$
and $14$\,dB. For each example, the secret image, CSI realizations,
and generated stego are held fixed across SNRs to isolate the
effect of channel noise. The displayed stego images retain a natural facial
appearance while changing identity bearing details of the secret,
including the eye region, mouth shape, and facial contours. These
examples illustrate how a visually plausible face can differ from
the secret in distinctive facial features. With the reciprocal CSI,
Bob reconstructs the secret with high visual fidelity, closely
preserving its facial structure, expression, and overall appearance,
the correspondence is particularly clear at $14$\,dB. In comparison,
the eavesdroppers' outputs exhibit changes in facial details still maintaining naturalness of the reconstructed images. This is enabled thanks to compact latent space representation without violation of original space of high-level semantics. The examples thus illustrate
the combination of stego naturalness and faithful legitimate
recovery across both datasets, complementing the quantitative
identity-match comparisons in Fig.~\ref{fig:main-swin} even though our framework involves only lightweight fine-tuning under frozen Latent Diffusion models and semantic encoders.

\subsection{Hyperparameter Ablations at 10 dB}
\label{ssec:hyperparameter-ablations}
We evaluate the anchoring scale and positive-pair distance tolerance on FFHQ at a test SNR of 10 dB, using SwinJSCC for image transmission.
% Generated from the completed 600-image evaluation; see the finite manifest.
\newcommand{\SigmaFiniteN}{576}
\newcommand{\SigmaFailureN}{24}
\newcommand{\SigmaFailurePct}{4.0}
\newcommand{\SigmaBobPSNR}{19.85}
\newcommand{\SigmaBobMatch}{62.5}
\newcommand{\SigmaEveOneMatch}{10.2}
\newcommand{\SigmaEveThreeMatch}{26.8}
\newcommand{\SigmaEveTwoPSNR}{13.40}

\subsubsection{Gaussian Anchoring Scale}
\begin{figure*}[!t]
\centering
\includegraphics[width=0.90\textwidth]{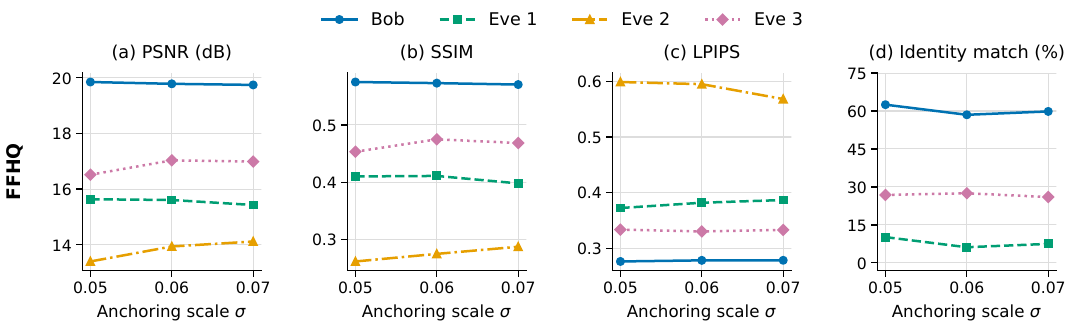}
\caption{Ablation of the $\mathcal L_3$ anchoring scale
$\sigma\in\{0.05,0.06,0.07\}$ on 1000 FFHQ images at evaluation SNR 10 dB,
with $m_+=1.0$. Panels show PSNR, SSIM, LPIPS, and identity-match
rate at threshold 0.7.}
\label{fig:ablation-sigma}
\end{figure*}

Figure~\ref{fig:ablation-sigma} compares legitimate reconstruction
and identity leakage across three Gaussian anchoring scales, with
$m_+=1.0$. Bob's reconstruction quality remains similar across the
evaluated configurations. PSNR ranges from $19.74$ to
$\SigmaBobPSNR$\,dB, SSIM from $0.571$ to $0.575$, and LPIPS from
$0.276$ to $0.278$. At $\sigma=0.05$, Bob achieves an identity-match
rate of $\SigmaBobMatch\%$, compared with
$\SigmaEveThreeMatch\%$ for Eve~3. At the main setting
$\sigma=0.07$, the corresponding rates are $59.8\%$ and $26.0\%$.
Bob therefore maintains a clear advantage in identity recovery,
while neither Bob's nor Eve~3's identity-match rate varies
monotonically with $\sigma$ over the tested range. However, Eve~1, whose observation is the received stego image, the
identity-match rates are $\SigmaEveOneMatch\%$, $6.2\%$, and
$7.5\%$ at $\sigma=0.05$, $0.06$, and $0.07$, respectively.
Although these rates are nonmonotonic, the received stego becomes
less similar to the secret in terms of PSNR and LPIPS as $\sigma$
increases. PSNR decreases from $15.63$ to $15.43$\,dB, while LPIPS
increases from $0.372$ to $0.387$. This trend is consistent with the
weaker quadratic anchoring penalty in~\eqref{eq:L3} at larger
$\sigma$, which allows greater deviations from the original
semantic code. The evaluated configurations thus exhibit reduced
stego--secret similarity while largely preserving Bob's
reconstruction fidelity.

\subsubsection{Positive-Distance Margin}
\begin{figure*}[!t]
\centering
\includegraphics[width=0.90\textwidth]{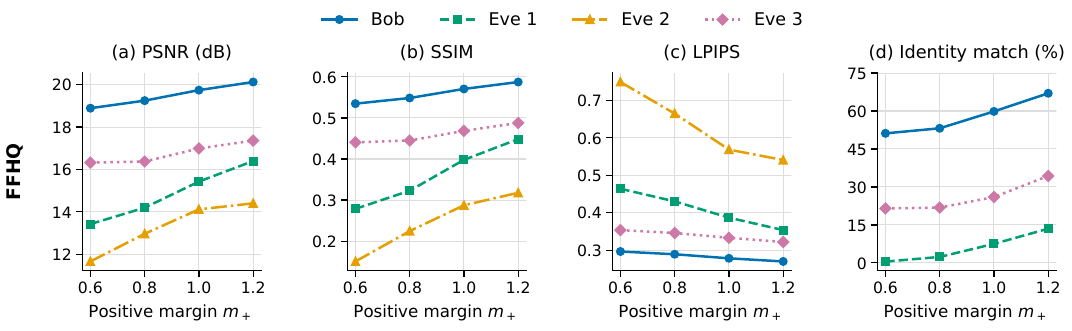}
\caption{Ablation of the $\mathcal L_2$ positive-distance margin
$m_+\in\{0.6,0.8,1.0,1.2\}$ at evaluation SNR 10 dB with $\sigma=0.07$. Panels show PSNR, SSIM, LPIPS, and identity-match
rate at threshold 0.7.}
\label{fig:ablation-margin}
\end{figure*}

Figure~\ref{fig:ablation-margin} varies the positive-distance
margin while fixing $\sigma=0.07$. Increasing $m_+$ improves the
reported reconstruction similarity for Bob and all three
eavesdroppers, indicated by PSNR, SSIM and LPIPS.
However, these quality improvements translate into different
absolute gains in identity recovery. From $m_+=0.6$ to $1.0$,
Bob's identity-match rate rises from $51.2\%$ to $59.8\%$, a gain
of $8.6$ percentage points. Eve~1 rises from $0.5\%$ to $7.5\%$
giving $7.0$ points gap, and Eve~3 from $21.5\%$ to $26.0\%$ giving $4.5$
points gap. Thus, over this interval, Bob gains more in identity
recovery than either measured eavesdropper, even though their
images also become more similar to the secret.
The Bob--Eve~3 identity-match gap consequently widens from $29.7$
to $33.8$ percentage points, attaining its largest value among
the plotted points at $m_+=1.0$. Increasing the margin
further to $1.2$ raises Bob's match rate to $67.0\%$, but Eve~3
gains $8.3$ points compared with Bob's $7.2$ points, narrowing
the gap to $32.7$ points accompanied with drastic increase in Eve~1's match rate to
$13.5\%$. The selected $m_+=1.0$ therefore offers a compromise
between legitimate identity recovery and leakage. This trade-off should be distinguished from the intended effect
of the positive term in~\eqref{eq:L2}. Decreasing $m_+$ shrinks
the region in which positive attraction stops, encouraging
$f_\psi(\zsem+\bm n_J,\bm c_{AB})$ to remain closer to
$f_\psi(\zsem,\bm c_{AB})$. This promotes consistency of the
forward mapping under semantic-channel noise, but does not by itself
guarantee better final reconstruction. Since the
positive and negative branches share $f_\psi$ and $g_\xi$, overly
strong attraction can compress useful semantic variation and
compete with forming distinct representations for mismatched
CSI.
%, while $\mathcal L_3$ also penalizes displacement.

\subsection{Effect of CSI Representation}
\label{ssec:representation-ablation}
% Two column-width tables share one float after the ablation figures.
% Energy concentration precedes identity-match rates, matching the discussion.
\begin{table*}[!t]
\begin{minipage}[t]{\columnwidth}
\centering
\caption{CSI energy concentration (mean $\pm$ standard deviation).}
\label{tab:csi-sparsity}
\footnotesize
\renewcommand{\arraystretch}{1.2}
\setlength{\tabcolsep}{2pt}
\begin{tabular*}{\columnwidth}{@{\extracolsep{\fill}}lccc@{}}
\hline
\shortstack{Top coefficients\\(entry count)} & Beamspace & \shortstack{Antenna--\\delay} & \shortstack{Raw antenna\\space} \\
\hline
$0.1\%$ (8) & $0.503\pm0.067$ & $0.082\pm0.024$ & $0.006\pm0.001$ \\
$1\%$ (82) & $0.907\pm0.021$ & $0.430\pm0.074$ & $0.051\pm0.003$ \\
$5\%$ (410) & $0.981\pm0.005$ & $0.874\pm0.046$ & $0.188\pm0.007$ \\
$10\%$ (819) & $0.992\pm0.002$ & $0.973\pm0.012$ & $0.316\pm0.008$ \\
\hline
\end{tabular*}

\end{minipage}\hfill
\begin{minipage}[t]{\columnwidth}
\centering
\caption{Identity-match rates (\%) across CSI representations.}
\label{tab:representation}
\footnotesize
\renewcommand{\arraystretch}{1.15}
\setlength{\tabcolsep}{4pt}
\begin{tabular*}{\columnwidth}{@{\extracolsep{\fill}}llrrr@{}}
\hline
Dataset & CSI representation & Bob & Eve~1 & Eve~3 \\
\hline
FFHQ & Beam--delay & 74.30 & \textbf{4.60} & \textbf{32.50} \\
FFHQ & Antenna--frequency & \textbf{84.33} & 80.33 & 66.50 \\
\hline
CelebA-HQ & Beam--delay & 56.70 & \textbf{2.00} & \textbf{19.50} \\
CelebA-HQ & Antenna--frequency & \textbf{60.17} & 55.83 & 35.50 \\
\hline
\end{tabular*}

\end{minipage}
\end{table*}

Table~\ref{tab:csi-sparsity} explains the suitability of beam--delay
conditioning through the concentration of CSI energy. Each entry
reports the mean $\pm$ standard deviation of the fraction of total
CSI energy contained in the specified largest-magnitude coefficients.
For a channel representation $\bm S$, this fraction is
$\sum_{(i,j)\in\mathcal I_K}|S_{ij}|^2/\|\bm S\|_F^2$,
where $\mathcal I_K$ contains the indices of its $K$ largest-magnitude
coefficients from $64 \times 128 = 8192$ entries. On average, the largest
$1\%$ of coefficients contain $90.7\%$ of the total energy in
the beam--delay domain, compared with $43.0\%$ in the antenna--delay domain
and $5.1\%$ in the antenna--frequency domain. Even the largest $0.1\%$ of
coefficients capture $50.3\%$ of the energy in the beam--delay domain,
whereas the corresponding fractions are only $8.2\%$ and
$0.6\%$. %With the largest $5\%$ of coefficients, the beam--delay domain
%already retains $98.1\%$ of the energy. These values indicate
%that the dominant channel structure is represented by relatively
%few high-energy components.  
This concentration is well aligned with the local receptive fields
of $g_\xi$. The delay transform separates propagation components
along the delay axis, and the spatial transform further resolves
them along the angular axis. Shared convolutional filters can extract local patterns around dominant angle–delay components and aggregate them into a compact CSI descriptor, which conditions the semantic transformation performed by the flow. The
unitary DFT transform preserves the total channel energy and its
utility lies in reorganizing that energy into a more concentrated
representation. 

Table~\ref{tab:representation} complements this structural evidence
with identity-match rates at $11$\,dB. For the evaluated models,
beam--delay conditioning yields substantially lower identity leakage:
Eve~1's match rate decreases from $80.3\%$ to $4.6\%$ on FFHQ
and from $55.8\%$ to $2.0\%$ on CelebA-HQ, while Eve~3's rate
decreases from $66.5\%$ to $32.5\%$ and from $35.5\%$ to
$19.5\%$, respectively. Bob's rates remain $74.3\%$ and
$56.7\%$ with beam--delay conditioning, compared with $84.3\%$
and $60.2\%$ with antenna--frequency conditioning. Bringing the two
tables together motivate the beam--delay domain as a compact CSI representation and
show a favorable recovery--concealment balance for the evaluated
beam--delay model. 

\subsection{Imperfect CSIT and TDD Estimate Mismatch}
\label{ssec:imperfect-csit}
\begin{figure}[b]
\centering
\includegraphics[width=0.90\columnwidth]{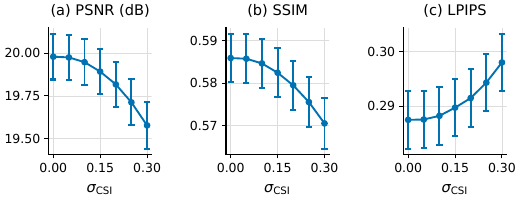}
\caption{Bob's reconstruction under imperfect transmitter CSI
at a fixed data-channel SNR of 10 dB with SwinJSCC and
1000 CelebA-HQ images. Bob has perfect receiver CSI, but
only Alice's CSI is perturbed. Error bars show image-level
95\% confidence intervals for the mean. The target transmitter-CSI
NMSE is $\sigma_{\mathrm{CSI}}^2$.}
\label{fig:imperfect-csit}
\end{figure}

Finally, we evaluate Bob’s sensitivity to mismatched transmitter and receiver CSI estimates under TDD operation. We perturb Alice’s estimate while keeping Bob’s estimate equal to the underlying channel realization.
 Considering that transmitter site is more challenging to acquire perfect CSI in practical scenarios, we simulated imperfect transmitter CSI by adding unreciprocal TDD channel scenario caused by imperfect CSIT. 
For a clean channel $\bm H_0$, the experiment uses
\begin{equation}
\begin{aligned}
\bm H_A &= \bm H_0+
\sigma_{\mathrm{CSI}}\sqrt{P_H/2}\,(\bm U+j\bm V),\\
\bm H_B &= \bm H_0,\qquad
P_H=\frac{\|\bm H_0\|_F^2}{N_tN_f},
\end{aligned}
\label{eq:imperfect-csit-protocol}
\end{equation}
where the entries of $\bm U$ and $\bm V$ are independent standard
normal variables. The conditional expected normalized
mean-square error of Alice's CSI is therefore
$\sigma_{\mathrm{CSI}}^2$. 
The experiment varies $\sigma_{\mathrm{CSI}}$ from $0$ to $0.3$, with both the image and semantic data
channels fixed at $10$\,dB. The images, clean channels, CSI-error
directions, and data-channel noise draws are paired across error
levels. Error bars are the saved mean $\pm 1.96s/\sqrt{1000}$,
where $s$ is the sample standard deviation across images.

As shown in Fig.~\ref{fig:imperfect-csit}, increasing the CSI-error
scale from zero to $0.3$ decreases Bob's PSNR from $19.98$ to
$19.58$\,dB and SSIM from $0.586$ to $0.571$, while increasing
LPIPS from $0.286$ to $0.294$. At $\sigma_{\mathrm{CSI}}=0.3$,
the target CSI NMSE is $-10.46$\,dB, and the mean
paired PSNR change is $-0.401\pm0.044$\,dB at the 95\% level.
The gradual degradation indicates robustness to the tested transmitter-side estimation errors, which produce mismatched semantic conditioning codes at Alice and Bob.
%The experiment isolates errors in CSI conditioning; it does not
%simulate imperfect equalization, precoding, RF-chain
%nonreciprocity, or receiver-CSI errors. It therefore supports
%robustness to the specified CSIT perturbation, rather than to
%all sources of TDD mismatch. Identity-match rates were not
%computed in this Bob-only CSI-error sweep.

% ========================================================
\section{Conclusion}
This paper presents a CSI-keyed coverless semantic steganography framework that uses locally derived channel descriptors to condition image generation and recovery without distributing a separate CSI-derived conditioning key. A beam–delay CSI feature extractor and a conditional Real NVP flow adapt semantic conditioning codes while the DiffAE backbone remains frozen. Joint training combines denoising compatibility under semantic-channel noise, a bounded triplet objective with a positive-pair distance tolerance, and Gaussian-inspired anchoring with log-Jacobian regularization. Evaluations on FFHQ and CelebA-HQ using SwinJSCC and NTSCC show an advantage for the legitimate receiver over the evaluated eavesdropper pipelines in reconstruction fidelity and identity recovery. The framework also exhibits gradual reconstruction degradation under the tested mismatch between transmitter and receiver CSI estimates. These results support further investigation of CSI-conditioned visual communication for AI agents, with adaptation confined to the added conditioning modules.

\bibliographystyle{IEEEtran}
\bibliography{reference}

% Appendix follows the main text and references.
\clearpage
\appendices

\section{Gaussian Anchoring and Latent Entropy under Channel Noise}
\label{sec:entropy-regularization}

This appendix derives the isotropic Gaussian reference from a
maximum-entropy principle, connects its input-density construction
to the flow log-determinant, and recovers the sample-dependent
anchoring loss in~\eqref{eq:L3}. The local flow expansions and
linearized channel-error assumptions are developed together in
Subsection~\ref{ssec:linearized-noisy-packing}, which establishes
the constrained entropy-packing result.

\subsection{Gaussian Reference from a Second-Moment Constraint}

Let $\bm U\sim p_\phi$ denote the clean semantic code and let
$\bm S$ denote independently sampled CSI. For fixed parameters
$\vartheta=(\psi,\xi)$, the descriptor
$\bm C_\xi=g_\xi(\bm S)$ is random through $\bm S$, and the
generated code is $\bm V_\vartheta=f_\psi(\bm U,\bm C_\xi)$.
Holding $\bm U=\bm u_0$ fixed while varying CSI therefore
defines the key-dependent conditional law
$\bm V_\vartheta\mid\bm U=\bm u_0$. 
%Conditioning on the CSI descriptor as well would remove this source of randomness.
%To choose a reference for the desired variation across keys,
%we consider candidate conditional densities of an output
%$\bm V$ given $\bm U$. Here $\bm V$ denotes a reference
%variable; its law need not be realized by the implemented
%$\bm V_\vartheta$. The latent coordinates and the law of $\bm U$
%are fixed throughout this reference selection.

\begin{IEEEproof}
Write $\bm m_{\bm u_0}=\E[\bm V\mid\bm U=\bm u_0]$.
At a fixed covariance, the Gaussian entropy bound follows from
the nonnegativity of the KL divergence to the Gaussian with the
same mean and covariance.
For the positive eigenvalues $\lambda_j$ of $\Sigma_{\bm u_0}$,
Jensen's inequality gives
\begin{equation}
\frac{1}{d_z}\sum_{j=1}^{d_z}\log\lambda_j
\leq\log\!\left(\frac{\operatorname{tr}\Sigma_{\bm u_0}}{d_z}\right).
\label{eq:covariance-logdet-trace}
\end{equation}
Averaging over $\bm U$ and applying Jensen once more yields
\begin{equation}
\begin{aligned}
h(\bm V\mid\bm U)
&\leq\frac12\E\log\!\left((2\pi e)^{d_z}\det\Sigma_{\bm U}\right)\\
&\leq\frac{d_z}{2}\E\log\!\left(
\frac{2\pi e}{d_z}\operatorname{tr}\Sigma_{\bm U}\right)\\
&\leq\frac{d_z}{2}\log\!\left(
\frac{2\pi e}{d_z}\E\operatorname{tr}\Sigma_{\bm U}\right)\\
&\leq\frac{d_z}{2}\log(2\pi e\sigma^2).
\end{aligned}
\label{eq:conditional-entropy-bound-chain}
\end{equation}
The first inequality in~\eqref{eq:conditional-entropy-bound-chain}
uses the maximum entropy of a Gaussian at a fixed covariance.
%For each $\bm u_0$, the KL divergence from the conditional
%density of $\bm V$ to
%$\mathcal N(\bm m_{\bm u_0},\Sigma_{\bm u_0})$ equals the
%entropy of that Gaussian minus $h(\bm V\mid\bm U=\bm u_0)$.
%Its nonnegativity gives the pointwise bound, which is then
%averaged over $\bm U$.
Equality requires Gaussian conditional
densities almost surely. The second inequality applies the concavity of the logarithm to
the covariance eigenvalues, as in~\eqref{eq:covariance-logdet-trace}.
Using $\log\det\Sigma_{\bm u_0}=\sum_j\log\lambda_j$ and
$\operatorname{tr}\Sigma_{\bm u_0}=\sum_j\lambda_j$, this step
bounds the determinant by the average variance per coordinate as equation~\eqref{eq:covariance-logdet-trace} shows.
The third inequality applies Jensen's inequality again, now
over $\bm U$: the expectation of the logarithm of a positive
random variable cannot exceed the logarithm of its expectation.
Together with the preceding equality condition, this requires
a common isotropic covariance across anchors.

The fourth inequality uses the second-moment constraint
in~\eqref{eq:gaussian-reference-moment-budget} and the decomposition
\begin{equation}
\begin{aligned}
\E\|\bm V-\bm U\|_2^2
&=\E\operatorname{tr}\Sigma_{\bm U}+\E\|\bm m_{\bm U}-\bm U\|_2^2.
\end{aligned}
\label{eq:anchor-variance-decomposition}
\end{equation}
The squared mean offset is nonnegative, so
$\E\operatorname{tr}\Sigma_{\bm U}\leq d_z\sigma^2$.
Substitution into the increasing logarithm gives the last bound.
Equality at this step requires the conditional mean to equal
the anchor.
Combined with the earlier equality conditions, this gives
exactly $\mathcal N(\bm u_0,\sigma^2I_{d_z})$ at almost every
anchor. Conversely, that family attains equality. The equality
conditions for the logarithmic Jensen bounds follow from strict
concavity.
\end{IEEEproof}

%Theorem~\ref{thm:conditional-gaussian-maxent} selects a Gaussian
%reference centered at each clean semantic code by maximizing
%conditional differential entropy under a mean-square displacement
%budget. In fixed latent coordinates, this provides a precise
%reference-design interpretation of information packing: the
%reference admits the largest conditional entropy within the
%allowed average displacement. It specifies a target for variation
%across CSI keys, rather than a maximum number of recoverable
%semantic bits.

\subsection{From the Gaussian Reference to the Anchoring Loss}

For the implemented conditional flow, define
\begin{equation}
\begin{aligned}
F_\vartheta(\bm u,\bm s)&=f_\psi(\bm u,g_\xi(\bm s)),\\
J_\vartheta(\bm u,\bm s)&=\partial_{\bm u}F_\vartheta(\bm u,\bm s),\\
\beta_\vartheta(\bm u,\bm s)&=\log|\det J_\vartheta(\bm u,\bm s)|.
\end{aligned}
\end{equation}
The Gaussian reference selected by
Theorem~\ref{thm:conditional-gaussian-maxent} is
\begin{equation}
q_\sigma(\bm v\mid\bm u_0)
=\mathcal N(\bm v;\bm u_0,\sigma^2I_{d_z}).
\end{equation}
Here $\bm u_0$ specifies the clean-code anchor, whereas $\bm u$
below is the free input vector. For each realized pair
$(\bm u_0,\bm s)$, the bijection $F_\vartheta(\cdot,\bm s)$
transforms this reference into the conditional input density
\begin{equation}
\begin{aligned}
\widetilde p_\vartheta(\bm u\mid\bm u_0,\bm s)
&=q_\sigma(F_\vartheta(\bm u,\bm s)\mid\bm u_0) \times\exp\bigl(\beta_\vartheta(\bm u,\bm s)\bigr).
\end{aligned}
\label{eq:sample-anchor-conditional-density}
\end{equation}
This is precisely~\eqref{eq:fixed-gaussian-density} with
$\bm\mu=\bm u_0$ and $\bm c=g_\xi(\bm s)$.
The change-of-variables formula ensures that the density
integrates to one over $\bm u$ for every realized anchor and CSI
pair. The descriptor remains random across samples, and
normalization also holds after averaging over CSI
\[
\E_{\bm S}\!\left[
\int\widetilde p_\vartheta(\bm u\mid\bm u_0,\bm S)
\,\mathrm d\bm u\right]=1,
\]
validating the normalized flow-input density.

\subsection{Latent Entropy Packing under Linearized Channel Noise}
\label{ssec:linearized-noisy-packing}
\label{sec:inverse-first-order}

We first derive the local channel-error model and then state a
conditional entropy-packing result under an explicit error-energy
constraint. 

\subsubsection{Local Forward and Inverse Expansions}
For a realized descriptor $\bm c=g_\xi(\bm s)$, we define
$F(\bm z):=f_\psi(\bm z,\bm c).$
Suppose $F$ is twice continuously differentiable near the clean
input $\bm u$, with nonsingular $J=J_F(\bm u)$, and set
$\bm v=F(\bm u)$. Differentiating
$F^{-1}(F(\bm z))=\bm z$ gives
\begin{equation}
\label{eq:inverse-jacobian-chain-rule}
J_{F^{-1}}(F(\bm z))J_F(\bm z)=I_{d_z},
J_{F^{-1}}(\bm v)=J^{-1}.
\end{equation}
If $J_F$ is $L_F$-Lipschitz on a neighborhood containing
$\{\bm u+t\bm n_J:0\leq t\leq1\}$, Taylor's theorem yields
\begin{equation}
\begin{aligned}
F(\bm u+\bm n_J)-F(\bm u)
&=J\bm n_J+\bm r_f(\bm n_J),\\
\|\bm r_f(\bm n_J)\|_2
&\leq\frac{L_F}{2}\|\bm n_J\|_2^2.
\end{aligned}
\label{eq:forward-first-order-error}
\end{equation}
%Likewise, if $J_{F^{-1}}$ is $L_{\mathrm{inv}}$-Lipschitz along the corresponding
%inverse segment, then
%\begin{equation}
%%\begin{aligned}
%^{-1}(\bm v+\bm n_D)-\bm u
%&=J^{-1}\bm n_D+\bm r_i(\bm n_D),\\
%\|\bm r_i(\bm n_D)\|_2
%&\leq\frac{L_{\mathrm{inv}}}{2}\|\bm n_D\|_2^2.
%\end{aligned}
%\label{eq:inverse-first-order-error}
%\end{equation}
Bob, $\bm u=\zsem$ is transmitted before the forward flow. Thus
\eqref{eq:forward-first-order-error} describes the error in his
regenerated conditioning code. 
%The inverse expansion concerns an error added after the flow. The required locality concerns the
%noise perturbation and does not require $F(\bm u)$ to be close to $\bm u$. These derivatives are evaluated for each realized
%CSI descriptor; the population calculation averages over random semantic inputs and CSI.

\subsubsection{Linearized Gaussian Error Model}
For the analysis below, we explicitly replace the nonlinear
regeneration error by the first-order model
\begin{equation}
\begin{aligned}
\bm E_\theta&=J_\theta(\bm U,\bm S)\bm N_J,\\
\bm N_J\mid(\bm U,\bm S)
&\sim\mathcal N(0,\nu_J^2(\bm U)I_{d_z}).
\end{aligned}
\label{eq:l3-forward-error}
\end{equation}
The positive variance function $\nu_J^2(\bm U)$ is fixed across
the compared mappings and satisfies
$\E|\log\nu_J^2(\bm U)|<\infty$. Equation~\eqref{eq:l3-forward-error}
is an explicit surrogate-model assumption, where the local Taylor bound
motivates neglecting the remainder for small perturbations. All noise-entropy
and error-energy statements below refer to this linearized model.

At a clean operating point, write $\log|\det J|=\kappa$.
The forward and error is
\begin{equation}
\begin{aligned}
\bm E_f&=J\bm N_J,&
\bm N_J&\sim\mathcal N(0,\nu_J^2I_{d_z}).
\end{aligned}
\label{eq:linearized-gaussian-errors}
\end{equation}
Their covariances are $\nu_J^2JJ^\top$ and
$\nu_D^2J^{-1}J^{-\top}$. For fixed positive noise variances,
the conditional Gaussian entropies at this operating point are
\begin{equation}
\begin{aligned}
h(\bm E_f)&=\frac{d_z}{2}\log(2\pi e\nu_J^2)+\kappa.
\end{aligned}
\label{eq:fixed-volume-error-entropies}
\end{equation}
Jensen's inequality applied to the eigenvalues of $JJ^\top$
and their reciprocals also gives
\begin{equation}
\begin{aligned}
\E\|\bm E_f\|_2^2&\geq d_z\nu_J^2e^{2\kappa/d_z}.
\end{aligned}
\label{eq:fixed-volume-mse-bounds}
\end{equation}
with equality when $JJ^\top=e^{2\kappa/d_z}I_{d_z}$.
Thus a determinant fixes the linearized noise entropy but, for
$d_z\geq2$, does not by itself bound the error energy from above.
We therefore impose a separate analytical tolerance
\begin{equation}
\begin{aligned}
M_\theta&:=\E\|\bm E_\theta\|_2^2=\E\!\left[\nu_J^2(\bm U)
\|J_\theta(\bm U,\bm S)\|_F^2\right]\leq\rho,
\end{aligned}
\label{eq:linearized-noise-budget}
\end{equation}
where $\rho>0$ is common to all compared mappings. This is an
additional assumption for the constrained analysis.

\subsubsection{Conditional Entropy Packing with a Noise Constraint}
%Assume that the frozen source law $p_\phi$ is a Lebesgue density,
Assume that $\bm U$ and $\bm S$ are independent, each conditional
flow is a diffeomorphism, and 
$\E|\log p_\phi(\bm U)|$,
$\E|\beta_\theta(\bm U,\bm S)|$, and
$D_\theta:=\E\|\bm V_\theta-\bm U\|_2^2$ are finite.
Define the clean conditional latent entropy and the linearized
conditional error entropy by
\begin{equation}
\begin{aligned}
H_\theta:=h(\bm V_\theta\mid\bm S),
R_\theta:=h(\bm E_\theta\mid\bm U,\bm S).
\end{aligned}
\label{eq:latent-and-error-entropies}
\end{equation}
The conditional change-of-variables identity
and the Gaussian error formula give, respectively,
\begin{equation}
\begin{aligned}
H_\theta&=h(\bm U)+\E\beta_\theta(\bm U,\bm S),\\
R_\theta&=h(\bm N_J\mid\bm U,\bm S) +\E\beta_\theta(\bm U,\bm S),\\
H_\theta-R_\theta
&=h(\bm U)-h(\bm N_J\mid\bm U,\bm S).
\end{aligned}
\label{eq:forward-conditional-error-entropy}
\end{equation}

Fixed source entropy and independent noise entropy fixes the right side of the equation, so clean and error entropies change together with the expected
log-determinant. Under these explicit assumptions, $\mathcal L_3$ therefore
supports maximum conditional latent entropy within the achieved
anchoring budget and the prescribed noise tolerance.
%, while respecting the budget for the other weighted losses. 

\end{document}